\documentclass[11pt,a4paper]{article}
\ifdefined\pdfoutput\pdfoutput=1\fi

\usepackage{iftex}
\ifPDFTeX
  \usepackage[T1]{fontenc}
\fi
\usepackage{lmodern,microtype}
\usepackage[a4paper,left=18mm,right=18mm,top=22mm,bottom=22mm]{geometry}
\usepackage{amsmath,amssymb,graphicx,xcolor}
\usepackage{cite}
\usepackage{hyperref}
\hypersetup{colorlinks=true,linkcolor=blue!45!black,citecolor=blue!45!black,urlcolor=blue!55!black}
\usepackage{mathtools,bm,booktabs,array,float}
\usepackage{tikz}
\usetikzlibrary{arrows.meta}
\numberwithin{equation}{section}
\allowdisplaybreaks[2]

\newcommand{\Tr}{\operatorname{Tr}}
\newcommand{\ii}{\mathrm{i}}
\newcommand{\dd}{\mathrm{d}}
\newcommand{\e}{\mathrm{e}}
\newcommand{\id}{\mathbb{I}}
\newcommand{\cC}{\mathcal{C}}
\newcommand{\cE}{\mathcal{E}}
\newcommand{\cR}{\mathcal{R}}
\newcommand{\cT}{\mathcal{T}}
\newcommand{\cN}{\mathcal{N}}
\newcommand{\cO}{\mathcal{O}}
\newcommand{\vf}{v_F}
\newcommand{\ket}[1]{\lvert#1\rangle}
\newcommand{\bra}[1]{\langle#1\rvert}

\newcommand{\abs}[1]{\left|#1\right|}
\newcommand{\PTR}{R_2}
\newcommand{\Klein}{\mathcal{K}}

\title{Fermionic negativity dynamics after a quench from a crosscap thermal pure state}
\author{Hui-Huang Chen, Jun-Jie Cai\\[0.4em]
  \small School of Physics, Jiangxi Normal University, Nanchang 330022, China\\
  \small\href{mailto:chenhh@jxnu.edu.cn}{\texttt{chenhh@jxnu.edu.cn}}}
\date{}

\begin{document}
\maketitle

\begin{abstract}
We study the time evolution of fermionic entanglement negativity between two disjoint intervals following a quench from a crosscap thermal pure state in a $(1+1)$-dimensional free Dirac conformal field theory. Using the replica construction for partial time reversal, we reduce the problem to vertex-operator correlation functions on the Klein bottle and express the negativity in terms of Jacobi theta functions. Our result holds for arbitrary finite $\beta/L$, where $\beta>0$ is the inverse-temperature parameter of the thermal pure state and $L$ is the spatial circumference. We also show that the fermionic negativity is exactly half of the R\'enyi mutual information of order $1/2$. When the interval lengths and both separations between them are much larger than $\beta$, the dynamics is governed by the circular overlap of ballistically propagating antipodal pairs. In the opposite limit where $\beta\gg L$, the negativity approaches its vacuum value with a geometry-dependent oscillatory correction that decays exponentially in $\beta/L$. We independently derive the small-$\beta$ result from a quasiparticle picture that keeps the full lattice dispersion, and we compute the fermionic negativity directly from Gaussian covariance matrices. Exact Gaussian lattice calculations agree closely with the full conformal field theory expression across a range of interval geometries at both small and intermediate values of $\beta/L$, and they match the quasiparticle prediction in the small-$\beta$ regime.
\end{abstract}

\tableofcontents
\vspace{1em}
\raggedbottom

\section{Introduction}
\label{sec:intro}

Understanding how quantum correlations spread and reorganize in isolated many-body systems out of equilibrium is a central question in statistical physics and quantum field theory \cite{AmicoReview,EisertAreaLaw,CalabreseCardy2004,CalabreseCardyReview}. In the standard global quantum quench introduced by Calabrese and Cardy, a system begins in a short-range entangled state, which is modeled in $(1+1)$-dimensional conformal field theory (CFT) by a regularized conformal boundary state, and then evolves unitarily under a gapless critical Hamiltonian \cite{CalabreseCardy,CalabreseCardy2006,CalabreseCardy2007}. In this conventional setting, entanglement growth is governed by pairs of entangled quasiparticles emitted locally from short-distance correlations that propagate ballistically across the system \cite{AlbaCalabresePNAS,AlbaCalabreseSciPost,CalabreseLectures}. More recently, attention has turned toward non-equilibrium dynamics starting from structured, long-range entangled states, such as conformal crosscap states, multipodal pair states, and rainbow states, where pre-existing nonlocal entanglement significantly changes the post-quench evolution \cite{WeiYoneta,ChalasCrosscap,ChalasMultipodal,SabadiniAlba,ChalasAsymmetry,ChenScramblingMpemba,Chalas2026}.

When we examine correlations between two disjoint subsystems $A_1$ and $A_2$ inside a larger system, tracing out the complement of $A=A_1\cup A_2$ leaves a mixed reduced density matrix. Unlike the entanglement entropy of a pure bipartite state, the mutual information built from the von Neumann entropies of these regions captures both classical and quantum correlations. Entanglement negativity provides a direct measure of mixed-state entanglement that goes beyond single-region entanglement entropies \cite{Peres,Horodecki,VidalWerner,Plenio}. In conformal field theory, the replica method relates moments of the partial transpose to correlation functions of branch-point twist fields \cite{CCT2012,CCT2013}, extending the twist-field approach used for entanglement entropy \cite{CardyCastroDoyon}. For fermionic systems, the formulation based on partial time reversal is well suited to free fermions both in conformal field theory and on the lattice \cite{Shapourian,ShapourianRyuFinite,MurcianoSymmetryNegativity}. In standard global quenches, the leading negativity is controlled by entangled quasiparticles shared between the two intervals \cite{CoserQuench,AlbaCalabreseNegativity,MurcianoAlbaCalabrese,ParezBonsignoriCalabrese,ChenNegativityQuench}. Recently, the negativity dynamics following quenches from bosonic crosscap states has been studied in Ref.~\cite{Chalas2026}. Here, we investigate the dynamics of fermionic negativity following a quench from a crosscap thermal pure state.

The initial state considered in this paper is built from a conformal crosscap state $\ket{\cC}$ \cite{Ishibashi,Fioravanti}. Unlike a boundary state, which imposes local reflection conditions along a spatial boundary, a crosscap identifies antipodal points on a spatial circle of circumference $L$. Crosscap states and their associated Klein-bottle partition functions have been widely studied both as probes of universal topological and conformal data at criticality \cite{TuKlein,ZhangKlein,TangKlein} and as solvable initial states in spin chains and integrable field theories \cite{CaetanoKomatsu,Gombor,HeJiang}, within the broader framework of integrable quantum quenches \cite{PiroliPozsgayVernier}. Because a crosscap links antipodal points across the entire circle, the state $\ket{\cC}$ carries long-range entanglement between diametrically opposite regions before time evolution begins. Unitary evolution under a local critical Hamiltonian then transports and reshapes this nonlocal entanglement across the circle, leading to revivals, plateaus, and other dynamical features that differ markedly from ordinary quenches \cite{WeiYoneta,ChalasCrosscap,SabadiniAlba,ChalasAsymmetry}. A related motivation comes from thermal pure states, which represent finite-temperature canonical ensembles using individual pure states \cite{SugiuraShimizu}. For lattice models with suitable antiunitary symmetries, these states can be prepared by applying imaginary-time evolution to antipodal pair states \cite{YonetaTPS}. For free fermions, imaginary-time evolution of a Gaussian crosscap yields the crosscap thermal pure state studied here. Its single-interval entanglement entropy was recently obtained using Klein-bottle CFT correlators, Gaussian covariance matrices, and a ballistic quasiparticle picture \cite{ChenTPQ}. In this work, we extend that analysis to mixed-state entanglement between two disjoint intervals $A_1$ and $A_2$.

We calculate the fermionic logarithmic negativity $\cE(t)$ and its normalized even replica moments $\cR_{n_e}(t)$ after a quench from the crosscap thermal pure state. The CFT calculation gives
\begin{equation}
  \log\cR_{n_e}(t)=\frac{n_e^2-4}{24n_e}\log\chi(t),
  \qquad
  \cE(t)=-\frac18\log\chi(t),
  \qquad n_e=2,4,\ldots,
  \label{eq:intromain}
\end{equation}
where $n_e$ denotes the even replica index and $\chi(t)$ is a cross ratio of Klein-bottle theta-function kernels defined in Section~\ref{sec:klein}. These formulas hold for any finite ratio $\beta/L$, where $\beta>0$ is the inverse-temperature parameter of the thermal pure state and $L$ is the circumference of the circle. The fermionic negativity is also exactly half of the R\'enyi mutual information of order $1/2$. When the interval lengths and both separations between them are much larger than $\beta$, the logarithmic negativity simplifies to the leading geometric law $\cE(t)=\pi\ell_{12}(t)/(4\beta)+\cO(1)$, where $\ell_{12}(t)$ measures the circular overlap of the two orientations of antipodal pairs shared between the intervals. The overlap formula applies to arbitrary disjoint interval geometries satisfying this scale separation. In the opposite regime where $\beta/L\gg1$, Euclidean state preparation projects the initial state close to the conformal vacuum. The negativity then approaches its ground-state value on the circle, with a leading oscillatory correction generically proportional to $\e^{-\pi\beta/L}\cos(4\pi t/L)$ and a geometry-dependent amplitude.

In the small-$\beta$ regime, we also derive the same scaling behavior independently from an antipodal quasiparticle picture that keeps the full tight-binding lattice dispersion. In this picture, the negativity carried by each shared pair equals its R\'enyi entropy of order $1/2$. When $\beta$ becomes comparable to $L$, the separation of scales needed to treat the initial antipodal correlations as spatially localized breaks down. For $\beta/L\gg1$, the dynamics is instead governed by quantum coherence between the vacuum and low-lying excited states. Finally, we present an exact Gaussian lattice method to compute the fermionic negativity and its even replica moments directly without requiring replica extrapolation. Across several interval geometries, our numerical lattice results agree well with the full theta-function expression at both small and intermediate $\beta/L$, and they match the full-dispersion quasiparticle prediction in the small-$\beta$ regime.

The rest of this paper is organized as follows. Section~\ref{sec:negativity} reviews fermionic entanglement negativity and outlines its replica and direct covariance-matrix formulations. Section~\ref{sec:cftsetup} introduces the crosscap thermal pure state in the free Dirac CFT and specifies the two-interval geometry. Section~\ref{sec:replica} derives the replica monodromies and maps them to vertex operators. Section~\ref{sec:klein} evaluates the Klein-bottle correlation functions and analyzes their small- and large-$\beta$ limits. Section~\ref{sec:qp} develops the ballistic quasiparticle picture in the small-$\beta$ regime. Section~\ref{sec:lattice} presents the exact Gaussian lattice calculation and compares the numerical results with our CFT and quasiparticle predictions. We conclude in Section~\ref{sec:discussion}.

\section{Fermionic entanglement negativity}
\label{sec:negativity}

\subsection{Partial time reversal and logarithmic negativity}

Consider a fermionic system divided into two disjoint subsystems $A_1$ and $A_2$ together with their environment $\bar A$, where $A=A_1\cup A_2$. Given a global density matrix $\rho$, the reduced density matrix of $A$ is $\rho_A=\Tr_{\bar A}\rho$. We assume that the global state preserves total fermion parity, which holds for the crosscap thermal pure state considered here. The reduced density matrix therefore commutes with the subsystem fermion-parity operator $(-1)^{F_A}$, meaning $[\rho_A,(-1)^{F_A}]=0$, where $F_A$ is the total fermion number operator in $A$. Although $\rho_A$ is generally a mixed state, our goal is to quantify the quantum entanglement between $A_1$ and $A_2$ rather than the entanglement between $A$ and $\bar A$.

For a standard tensor-product bipartition, the logarithmic negativity is defined using the trace norm of the partial transpose on $A_2$,
\begin{equation}
  \cE_{\mathrm{PT}}=\log\|\rho_A^{T_2}\|_1,
  \qquad
  \rho_A^{T_2}=(\id_{A_1}\otimes T_{A_2})\rho_A,
  \label{eq:ordinaryPT}
\end{equation}
where $\id_{A_1}$ is the identity operator on $A_1$ and $T_{A_2}$ denotes transposition on $A_2$. The trace norm of an operator $X$ is given by
\begin{equation}
  \|X\|_1=\Tr\sqrt{X^\dagger X}
  =\Tr\sqrt{XX^\dagger},
  \label{eq:traceNorm}
\end{equation}
which equals the sum of its singular values. In fermionic systems, however, local operator algebras obey canonical anticommutation relations and carry a $\mathbb{Z}_2$-graded structure. Because of this grading, the conventional matrix partial transpose is not well adapted to fermionic degrees of freedom. In particular, when applied to a fermionic Gaussian state, the ordinary partial transpose generally yields a sum of two Gaussian operators rather than a single Gaussian operator \cite{EislerZimboras,CoserDisjoint}. A natural alternative is the fermionic partial time reversal (PTR), which respects the fermionic algebra and keeps Gaussian operators within the Gaussian class \cite{Shapourian,ShapourianRyuFinite}.

To define fermionic PTR, we introduce Majorana operators for the fermionic modes in $A$. Letting $c_r$ and $c_r^\dagger$ denote the annihilation and creation operators for the $r$-th complex fermion mode, we define
\begin{equation}
  \gamma_{2r-1}=c_r+c_r^\dagger,
  \qquad
  \gamma_{2r}=-\ii(c_r-c_r^\dagger),
  \qquad
  \gamma_i^\dagger=\gamma_i,
  \qquad
  \{\gamma_i,\gamma_j\}=2\delta_{ij}.
  \label{eq:MajoranaDef}
\end{equation}
Let $\mathcal I_1$ and $\mathcal I_2$ denote the index sets of Majorana operators belonging to $A_1$ and $A_2$, respectively. For ordered subsets $I=\{i_1<\cdots<i_p\}\subseteq\mathcal I_1$ and $J=\{j_1<\cdots<j_m\}\subseteq\mathcal I_2$, we define the Majorana monomials
\begin{equation}
  \gamma_I^{(1)}=\gamma_{i_1}\cdots\gamma_{i_p},
  \qquad
  \gamma_J^{(2)}=\gamma_{j_1}\cdots\gamma_{j_m},
  \qquad
  \gamma_{\varnothing}^{(1)}=\gamma_{\varnothing}^{(2)}=\id,
  \label{eq:MajoranaMonomials}
\end{equation}
where $\id$ is the identity operator. These monomials form a complete operator basis on $A$. Because $\rho_A$ is even under fermion parity, its expansion contains only terms with even total Majorana degree $|I|+|J|$:
\begin{equation}
  \rho_A=
  \sum_{\substack{I\subseteq\mathcal I_1,\;J\subseteq\mathcal I_2\\
                  |I|+|J|\equiv 0\; (\mathrm{mod}\,2)}}
  w_{I,J}\,\gamma_I^{(1)}\gamma_J^{(2)},
  \label{eq:rhoMajoranaExpansion}
\end{equation}
where $w_{I,J}$ are expansion coefficients and all Majorana operators in $A_1$ are placed to the left of those in $A_2$. Fermionic PTR is defined as a linear map on this operator basis. Specifically, a monomial containing $m$ Majorana operators in $A_2$ acquires a phase factor $\ii^m$:
\begin{equation}
  \left(\gamma_{i_1}\cdots\gamma_{i_p}\gamma_{j_1}\cdots\gamma_{j_m}\right)^{\PTR}
  =\ii^m\gamma_{i_1}\cdots\gamma_{i_p}\gamma_{j_1}\cdots\gamma_{j_m},
  \label{eq:PTRdefinition}
\end{equation}
where $i_1,\ldots,i_p\in\mathcal I_1$, $j_1,\ldots,j_m\in\mathcal I_2$, and $p+m$ is even. This Majorana definition agrees with the standard fermionic partial time reversal up to a local unitary transformation on $A_2$, which leaves all singular values unchanged. Unlike the conventional partial transpose, this phase rule preserves the Gaussian form of any fermionic Gaussian state. In general, $\rho_A^{\PTR}$ is not Hermitian. When $\rho_A$ is Hermitian, the adjoint $(\rho_A^{\PTR})^\dagger$ is obtained by replacing $\ii^m$ with $(-\ii)^m$ in \eqref{eq:PTRdefinition}.

The fermionic logarithmic negativity is defined as
\begin{equation}
  \cE=\log\|\rho_A^{\PTR}\|_1
  =\log\Tr\sqrt{\rho_A^{\PTR}(\rho_A^{\PTR})^\dagger},
  \label{eq:negativityDefinition}
\end{equation}
where the square root denotes the positive semidefinite operator square root. If the singular values of $\rho_A^{\PTR}$ are $s_j$, then $\cE=\log\sum_j s_j$. Because $\rho_A^{\PTR}$ is generally non-Hermitian, its singular values rather than its eigenvalues determine the negativity. Throughout this paper, $\cE$ denotes this fermionic logarithmic negativity.

\subsection{Even replica moments}

To compute $\cE$ in conformal field theory, we consider the normalized even replica moments
\begin{equation}
  \cR_{n_e}=\frac{\Tr\bigl[(\rho_A^{\PTR}(\rho_A^{\PTR})^\dagger)^{n_e/2}\bigr]}{\Tr\rho_A^{n_e}},
  \qquad n_e=2,4,\ldots .
  \label{eq:replicaMoments}
\end{equation}
The numerator equals $\sum_j s_j^{n_e}$ and, for even integer $n_e$, consists of $n_e$ alternating factors of $\rho_A^{\PTR}$ and $(\rho_A^{\PTR})^\dagger$. This alternating product provides the appropriate replica representation for the trace norm. Dividing by the ordinary moment $\Tr\rho_A^{n_e}$ removes factors common to both replica partition functions, including their local endpoint normalizations in the continuum. In the quasiparticle description, this denominator also cancels contributions from pairs that are not shared between $A_1$ and $A_2$.

The Majorana monomials are orthogonal with respect to the Hilbert--Schmidt inner product. Because the phase factor $\ii^m$ in \eqref{eq:PTRdefinition} has unit modulus, partial time reversal preserves this inner product. In particular, for $n_e=2$ we have
\begin{equation}
  \Tr\bigl[\rho_A^{\PTR}(\rho_A^{\PTR})^\dagger\bigr]=\Tr\rho_A^2,
  \qquad \cR_2=1.
  \label{eq:R2}
\end{equation}
In the limit $n_e\to1$, the analytic continuation of the numerator gives the trace norm $\|\rho_A^{\PTR}\|_1$, while the denominator approaches $\Tr\rho_A=1$. The logarithmic negativity is therefore obtained through
\begin{equation}
  \cE=\lim_{n_e\to1}\log\cR_{n_e},
  \label{eq:logneg}
\end{equation}
where the limit is taken after analytic continuation from the even integer values $n_e=2,4,\ldots$. Odd moments of $\rho_A^{\PTR}$ itself are not needed in this construction.

\subsection{Direct evaluation through R\'enyi entropies}

The logarithmic negativity can also be rewritten directly in terms of a normalized, positive semidefinite density matrix. Using \eqref{eq:R2}, we define the composite state
\begin{equation}
  \rho_\times=\frac{\rho_A^{\PTR}(\rho_A^{\PTR})^\dagger}{\Tr\rho_A^2}.
  \label{eq:rhoCross}
\end{equation}
For any normalized density matrix $\rho$, the R\'enyi entropy of order $\alpha$ is $S_\alpha(\rho)=(1-\alpha)^{-1}\log\Tr\rho^\alpha$, with the von Neumann entropy recovered in the limit $\alpha\to1$. Substituting \eqref{eq:rhoCross} into \eqref{eq:replicaMoments} gives
\begin{align}
  \log\cR_{n_e}
  &=\frac{n_e}2\log\Tr\rho_A^2+\log\Tr\rho_\times^{n_e/2}-\log\Tr\rho_A^{n_e}\notag\\
  &=-\frac{n_e}2 S_2(\rho_A)+\left(1-\frac{n_e}2\right)S_{n_e/2}(\rho_\times)
  +(n_e-1)S_{n_e}(\rho_A).
  \label{eq:RenyiRatioEntropy}
\end{align}
Similarly, factoring out the positive scalar $\Tr\rho_A^2$ from the square root in \eqref{eq:negativityDefinition} yields
\begin{equation}
  \cE=\frac12\left[S_{1/2}(\rho_\times)-S_2(\rho_A)\right].
  \label{eq:negEntropy}
\end{equation}
Equations~\eqref{eq:RenyiRatioEntropy} and \eqref{eq:negEntropy} allow us to evaluate $\log\cR_{n_e}$ and $\cE$ without replica extrapolation whenever the spectra of $\rho_A$ and $\rho_\times$ are known. For a fermionic Gaussian state, both $\rho_A$ and $\rho_\times$ are Gaussian because partial time reversal preserves Gaussianity and products of Gaussian operators remain Gaussian \cite{Shapourian,ShapourianRyuFinite}. Their R\'enyi entropies are therefore completely determined by their covariance matrices, as exploited in the exact lattice calculation of Section~\ref{sec:lattice}.

\section{Crosscap thermal pure state in the free Dirac CFT}
\label{sec:cftsetup}

\subsection{Bosonization and compact-boson conventions}

We consider a $(1+1)$-dimensional massless free Dirac fermion with central charge $c=1$ on a spatial circle of circumference $L$, working in units with $\hbar=1$ and the propagation velocity set to unity. We use Abelian bosonization to express the fermionic theory in terms of a compact free scalar field $\phi$ at the free-fermion radius \cite{DiFrancesco,Polchinski}. Following the coordinate conventions of Ref.~\cite{ChenTPQ}, we introduce the dimensionless cylinder coordinates
\begin{equation}
  \sigma = \frac{2\pi x}{L},
  \qquad
  y = \frac{2\pi}{L}(\tau_{\mathrm{E}}-\ii x),
  \qquad
  \bar{y} = \frac{2\pi}{L}(\tau_{\mathrm{E}}+\ii x),
  \label{eq:dimensionlesscoords}
\end{equation}
where $x\in[0,L)$ is the spatial coordinate and $\tau_{\mathrm{E}}$ is Euclidean time. 

The compact boson decomposes into holomorphic and antiholomorphic chiral fields,
\begin{equation}
  \phi(y,\bar{y}) = \varphi(y) + \bar{\varphi}(\bar{y}),
  \qquad
  \phi \sim \phi + 2\pi R,
  \label{eq:compactboson}
\end{equation}
where $R$ is the compactification radius, with $R=1$ at the free-fermion point in our normalization. The chiral field normalizations are fixed by the operator product expansions
\begin{equation}
  \varphi(y)\varphi(0) \sim -\log y,
  \qquad
  \bar{\varphi}(\bar{y})\bar{\varphi}(0) \sim -\log\bar{y}.
  \label{eq:bosonOPE}
\end{equation}
A normal-ordered vertex operator with left and right $U(1)$ charges $(k,\bar k)$ is defined by
\begin{equation}
  V_{k,\bar k}(y,\bar{y})
  = \mathopen{:} \exp\bigl[\ii k\varphi(y) + \ii\bar k\bar{\varphi}(\bar{y})\bigr] \mathclose{:}\,,
  \label{eq:vertexdef}
\end{equation}
and carries conformal weights
\begin{equation}
  h = \frac{k^2}{2},
  \qquad
  \bar{h} = \frac{\bar k^2}{2}.
  \label{eq:vertexweights}
\end{equation}
At $R=1$, the left- and right-moving components of the Dirac fermion are bosonized as
\begin{equation}
  \psi(y) \sim \e^{\ii\varphi(y)},
  \qquad
  \bar{\psi}(\bar{y}) \sim \e^{\ii\bar{\varphi}(\bar{y})},
  \label{eq:bosonization}
\end{equation}
where Klein factors that ensure mutual anticommutation are omitted since they drop out of the charge-neutral correlation functions considered here.

On the cylinder, the chiral bosons have the following mode expansions
\begin{align}
  \varphi(y) &= \varphi_0 - \ii\alpha_0 y + \ii\sum_{m\neq 0}\frac{\alpha_m}{m}\e^{-my},
  \notag\\
  \bar{\varphi}(\bar{y}) &= \bar{\varphi}_0 - \ii\bar{\alpha}_0\bar{y} + \ii\sum_{m\neq 0}\frac{\bar{\alpha}_m}{m}\e^{-m\bar{y}},
  \label{eq:modeexpansion}
\end{align}
where $\varphi_0, \bar{\varphi}_0$ are zero-mode position operators and the oscillators $\alpha_m, \bar{\alpha}_m$ satisfy the Heisenberg commutation relations
\begin{equation}
  [\alpha_m,\alpha_n] = m\delta_{m+n,0},
  \qquad
  [\bar{\alpha}_m,\bar{\alpha}_n] = m\delta_{m+n,0}.
  \label{eq:oscillatoralgebra}
\end{equation}
Labeling the zero-mode eigenstates $\ket{n,w}$ by momentum $n\in\mathbb{Z}$ and winding number $w\in\mathbb{Z}$, the zero-mode eigenvalues are
\begin{equation}
  \alpha_0 = \frac{n}{R} + \frac{wR}{2},
  \qquad
  \bar{\alpha}_0 = \frac{n}{R} - \frac{wR}{2}.
  \label{eq:zeromodes}
\end{equation}
In terms of the Virasoro zero modes $L_0$ and $\bar{L}_0$, the Hamiltonian on the circle is
\begin{equation}
  H = \frac{2\pi}{L}\left(L_0 + \bar{L}_0 - \frac{c}{12}\right).
  \label{eq:Hphysical}
\end{equation}

\subsection{Conformal crosscap state}

Geometrically, a crosscap is introduced by identifying antipodal points on a boundary circle, $\sigma\sim\sigma+\pi$. In radial quantization, a conformal crosscap state $\ket{\cC}$ satisfies the Virasoro gluing conditions \cite{Ishibashi,Fioravanti}
\begin{equation}
  \bigl(L_m - (-1)^m \bar{L}_{-m}\bigr)\ket{\cC} = 0,
  \qquad m \in \mathbb{Z},
  \label{eq:crosscapVirasoro}
\end{equation}
where $L_m$ and $\bar{L}_m$ are the holomorphic and antiholomorphic Virasoro generators. For the free compact boson, the Virasoro gluing conditions are satisfied by the following choice of oscillator gluing conditions:
\begin{equation}
  \bigl(\alpha_m - (-1)^m \bar{\alpha}_{-m}\bigr)\ket{\cC} = 0,
  \qquad m \in \mathbb{Z}.
  \label{eq:crosscaposcillator}
\end{equation}
Setting $m=0$ in \eqref{eq:crosscaposcillator} gives $(\alpha_0-\bar{\alpha}_0)\ket{\cC}=0$. From \eqref{eq:zeromodes}, this requires the winding number to vanish ($w=0$), while the momentum quantum number $n\in\mathbb{Z}$ remains unrestricted. Combining the zero-mode contribution with the solution of the nonzero-mode gluing conditions, we obtain the following explicit form of the crosscap state \cite{ChenTPQ}
\begin{equation}
  \ket{\cC} = \cN \exp\!\left[\sum_{m=1}^{\infty}\frac{(-1)^m}{m}\alpha_{-m}\bar{\alpha}_{-m}\right] \sum_{n\in\mathbb{Z}}\ket{n,0},
  \label{eq:explicitcrosscap}
\end{equation}
where $\cN$ is an overall normalization factor.

We now construct the initial state by applying imaginary-time evolution to the crosscap state and then evolving unitarily with $H$ in real time:
\begin{equation}
  \ket{\Psi_\beta} = \frac{\e^{-\beta H/4}\ket{\cC}}{\sqrt{\bra{\cC}\e^{-\beta H/2}\ket{\cC}}},
  \qquad
  \ket{\Psi_\beta(t)} = \e^{-\ii Ht}\ket{\Psi_\beta}.
  \label{eq:introstate}
\end{equation}
We call $\ket{\Psi_\beta}$ the crosscap thermal pure state, where $\beta>0$ plays the role of an effective inverse temperature. The imaginary-time evolution $\e^{-\beta H/4}$ regularizes the conformal crosscap state and makes the resulting state normalizable.

The normalization of the state in \eqref{eq:introstate} is determined by the Klein-bottle partition function
\begin{equation}
  Z_{\cC}(\beta) = \bra{\cC}\e^{-\beta H/2}\ket{\cC}.
  \label{eq:Kleinpartition}
\end{equation}
In the Euclidean path integral, the bra and ket impose crosscap identifications at the two ends of a cylinder of temporal width $\beta/2$, giving rise to the non-orientable geometry of a Klein bottle. 

\subsection{Interval geometry}

Consider two disjoint intervals $A=A_1\cup A_2$ on the spatial circle,
\begin{equation}
  A_1=[x_1,x_2],\qquad A_2=[x_3,x_4],\qquad
  x_1<x_2<x_3<x_4,
  \label{eq:intervals}
\end{equation}
with interval lengths $\ell_1=x_2-x_1$, $\ell_2=x_4-x_3$, and separation $d=x_3-x_2$. Using translation invariance, we may set $x_1=0$ and parameterize the intervals as
\begin{equation}
  A_1=[0,\ell_1],\qquad A_2=[\ell_1+d,\ell_1+d+\ell_2],
  \label{eq:placedintervals}
\end{equation}
where $\ell_1,\ell_2,d>0$. The time-dependent reduced density matrix is
\begin{equation}
  \rho_A(t)=\Tr_{\bar A}\ket{\Psi_\beta(t)}\bra{\Psi_\beta(t)},
  \label{eq:rhoA}
\end{equation}
and its fermionic logarithmic negativity is defined by \eqref{eq:negativityDefinition}. 

\begin{figure}[t]
  \centering
  \includegraphics[width=\textwidth]{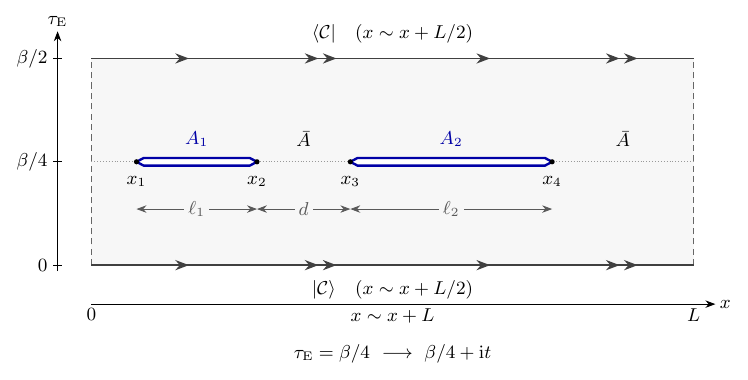}
  \caption{Euclidean path-integral representation of the reduced density matrix $\rho_A$ at $t=0$, where $A=A_1\cup A_2$. Crosscap identifications $x\sim x+L/2$ are imposed at $\tau_{\mathrm E}=0$ and $\beta/2$. The cuts along $A_1$ and $A_2$ are left open, while the complement $\bar A$ is sewn together. The time-dependent reduced density matrix $\rho_A(t)$ is obtained by placing the two intervals at $\tau_{\mathrm E}=\beta/4+\ii t$.} 
  \label{fig:rdmgeometry}
\end{figure}
Figure~\ref{fig:rdmgeometry} illustrates the Euclidean path-integral geometry for $\rho_A$. To study the time evolution of the fermionic negativity, we place the two intervals $A_1$ and $A_2$ at $\tau_{\mathrm E}=\beta/4+\ii t$. The coordinates of the four endpoints are then given by
\begin{equation}
  y_i = \frac{2\pi}{L}\left(\frac{\beta}{4}+\ii t-\ii x_i\right),
  \qquad
  \bar{y}_i = \frac{2\pi}{L}\left(\frac{\beta}{4}+\ii t+\ii x_i\right),
  \label{eq:lorentzianpoints}
\end{equation}
where $x_i$ ($i=1,2,3,4$) denotes the spatial coordinate of the $i$-th interval endpoint. The modular parameter of the double-cover torus of the Klein bottle is
\begin{equation}
  \tau = \ii\frac{\beta}{L}.
  \label{eq:Kleinmodulus}
\end{equation}
For later convenience, we define the following dimensionless quantities
\begin{equation}
  x_{ij} = \frac{x_i-x_j}{L},
  \qquad
  s = \frac{2t}{L}.
  \label{eq:dimensionlessvars}
\end{equation}
Then the four positive dimensionless separations are
\begin{equation}
  x_{41}=\frac{\ell_1+d+\ell_2}{L},\qquad x_{32}=\frac{d}{L},
  \qquad x_{31}=\frac{\ell_1+d}{L},\qquad x_{42}=\frac{d+\ell_2}{L}.
  \label{eq:fourseparations}
\end{equation}

\section{Replica construction and twist fields}
\label{sec:replica}

\subsection{Replica monodromies}

The replica construction for two disjoint intervals in CFT has been analyzed in detail, with particular attention to the role of fermionic spin structures \cite{CCTTwoIntervals,SpinStructures}. For a free Dirac fermion, bosonization maps the decoupled replica Fourier modes directly to vertex-operator correlation functions \cite{CasiniHuerta,ShapourianRuggiero}. To evaluate \eqref{eq:replicaMoments}, we introduce $n_e$ copies of the Dirac fermion labeled by $a=0,1,\ldots,n_e-1$, where $n_e$ is an even positive integer. The ordinary moment $\Tr\rho_A^{n_e}$ corresponds to cyclic sewing across both intervals $A_1$ and $A_2$, including the fermionic antiperiodic boundary sign across the $n_e$-sheeted branch cut:
\begin{equation}
  (P\psi)^{(a)}=\begin{cases}
  \psi^{(a+1)}, & 0\leq a<n_e-1,\\
  -\psi^{(0)}, & a=n_e-1,
  \end{cases}
  \qquad P^{n_e}=-\id,
  \label{eq:cyclicmonodromy}
\end{equation}
where $P$ is the replica monodromy matrix. In the numerator of \eqref{eq:replicaMoments}, the sewing across $A_1$ remains governed by $P$, whereas the alternating product of $\rho_A^{\PTR}$ and $(\rho_A^{\PTR})^\dagger$ replaces the monodromy matrix on $A_2$ by \cite{Shapourian,ShapourianRuggiero,MurcianoSymmetryNegativity}
\begin{equation}
  P_R=-P^{-1}.
  \label{eq:PTRmonodromy}
\end{equation}
The extra minus sign arises from the alternating adjoints in \eqref{eq:replicaMoments}. When $n_e=2$, $P^2=-\id$ implies $P_R=P$, which agrees with the identity \eqref{eq:R2}.

The monodromy matrices $P$ and $P_R$ are real, orthogonal, and mutually commuting. They are simultaneously diagonalized by the discrete Fourier matrix
\begin{equation}
  U_{ka}=\frac{1}{\sqrt{n_e}}\e^{-2\pi\ii ak/n_e},
  \qquad k=-\frac{n_e-1}{2},-\frac{n_e-3}{2},\ldots,\frac{n_e-1}{2},
  \label{eq:replicaFourier}
\end{equation}
which yields eigenvalues $\e^{2\pi\ii k/n_e}$ for $P$ and $-\e^{-2\pi\ii k/n_e}$ for $P_R$.

\subsection{Vertex-operator representation}

The diagonal monodromy phases in each Fourier sector $k$ can be implemented by inserting local twist fields at the interval endpoints. At the free-fermion compactification radius $R=1$, these twist fields correspond to vertex operators carrying equal holomorphic and antiholomorphic $U(1)$ charges \cite{Shapourian,ShapourianRuggiero,MurcianoSymmetryNegativity}. Using the conventions of \eqref{eq:vertexdef}, the charges associated with $A_1$ and $A_2$ in the time-reversed moment are
\begin{equation}
  q_k=\frac{k}{n_e},\qquad
  \widetilde q_k=-\frac{k}{n_e}+\frac12\operatorname{sgn}(k),
  \label{eq:PTRcharges}
\end{equation}
where $\operatorname{sgn}(k)$ is the sign of $k$. The second charge satisfies $\e^{2\pi\ii\widetilde q_k}=-\e^{-2\pi\ii k/n_e}$. Because the monodromy fixes each charge only modulo an integer, we choose the representative of smallest magnitude in the interval $(-1/2,1/2)$, following the standard continuum twist-field construction \cite{ShapourianRyuFinite,MurcianoSymmetryNegativity}. We denote the corresponding twist operators by
\begin{equation}
  \cT_k=V_{q_k,q_k},\qquad \widetilde{\cT}_k=V_{\widetilde q_k,\widetilde q_k},
  \label{eq:sectorTwist}
\end{equation}
while $\bar{\cT}_k=V_{-q_k,-q_k}$ and $\overline{\widetilde{\cT}}_k=V_{-\widetilde q_k,-\widetilde q_k}$ denote their conjugate operators. Up to non-universal endpoint normalization constants, the two replica partition functions are given by
\begin{align}
  \Tr[\rho_A(t)^{n_e}]&\propto\prod_k
  \bigl\langle \cT_k(1)\bar{\cT}_k(2)\cT_k(3)\bar{\cT}_k(4)\bigr\rangle_{\Klein},
  \label{eq:ordinarytwist}\\
  \Tr\bigl[(\rho_A^{\PTR}(t)(\rho_A^{\PTR}(t))^\dagger)^{n_e/2}\bigr]&\propto\prod_k
  \bigl\langle\cT_k(1)\bar{\cT}_k(2)\widetilde{\cT}_k(3)\overline{\widetilde{\cT}}_k(4)\bigr\rangle_{\Klein},
  \label{eq:PTRtwist}
\end{align}
where the argument $i\in\{1,2,3,4\}$ stands for the insertion coordinates $(y_i,\bar y_i)$ in \eqref{eq:lorentzianpoints}, and $\langle\cdots\rangle_{\Klein}$ denotes the expectation value normalized by the single-sector Klein-bottle partition function. Because the set of charges $\{\widetilde q_k\}$ is a permutation of $\{q_k\}$, the total scaling dimension at every endpoint is identical in both moments:
\begin{equation}
  \sum_k q_k^2=\sum_k\widetilde q_k^2=\Delta_{n_e},\qquad
  \Delta_{n_e}=\frac1{12}\left(n_e-\frac1{n_e}\right).
  \label{eq:sumdimensions}
\end{equation}
Since the two sets of charges differ only by a permutation, the products of local twist-field normalization factors are identical in the two replica partition functions, provided the same normalization convention is used. Consequently, these factors, together with the ultraviolet cutoff dependence at the four endpoints, cancel in the ratio $\cR_{n_e}$.

\section{Fermionic negativity on the Klein bottle}
\label{sec:klein}

\subsection{Vertex correlators on the Klein bottle}

The moments in \eqref{eq:ordinarytwist} and \eqref{eq:PTRtwist} require four-point functions of vertex operators on the Klein bottle. We begin with the equal-time two-point function of operators carrying opposite charges $(q,q)$ and $(-q,-q)$ at the insertion points \eqref{eq:lorentzianpoints}. This two-point function is derived in Ref.~\cite{ChenTPQ} and in the notation of \eqref{eq:Kleinmodulus} and \eqref{eq:dimensionlessvars}, the finial result reads
\begin{equation}
  \bigl\langle V_{q,q}(i)V_{-q,-q}(j)\bigr\rangle_{\Klein}
  =\left[\frac{|\eta(\tau)|^6\,|\theta_2\!\left(s+x_{ij}-\frac{\tau}{2}\,\middle|\,\tau\right)|
  |\theta_2\!\left(s-x_{ij}-\frac{\tau}{2}\,\middle|\,\tau\right)|}
  {|\theta_1(x_{ij}\mid\tau)|^2\,|\theta_2\!\left(s-\frac{\tau}{2}\,\middle|\,\tau\right)|^2}\right]^{q^2},
  \label{eq:Kleinvertexorig}
\end{equation}
where $\eta(\tau)$ is the Dedekind eta function and our theta-function conventions are given in Appendix~\ref{app:theta}. The $\theta_1$ factors originate from contractions within each chirality, while the $\theta_2$ factors encode the mixed-chirality contractions induced by the antipodal crosscap identification. The shift by $-\tau/2$ in the arguments of the $\theta_2$ functions can be eliminated using the half-period identity
\begin{equation}
  \theta_2\!\left(z-\frac{\tau}{2}\,\middle|\,\tau\right)
  =\e^{-\ii\pi\tau/4+\ii\pi z}\theta_3(z\mid\tau).
  \label{eq:halfperiod}
\end{equation}
Since $\tau=\ii\beta/L$ and $s,x_{ij}\in\mathbb{R}$, the modulus of the exponential prefactor in \eqref{eq:halfperiod} is $\e^{\pi\beta/(4L)}$, independent of the real argument $z$. Hence the exponential factors cancel exactly between the numerator and denominator of \eqref{eq:Kleinvertexorig}. Moreover, for real arguments and purely imaginary $\tau$, $\theta_1$ is real-valued and $\theta_3$ is strictly positive, allowing us to drop the absolute value signs on the theta functions. The normalized two-point function thus simplifies to
\begin{equation}
  \bigl\langle V_{q,q}(i)V_{-q,-q}(j)\bigr\rangle_{\Klein}
  =\left[\frac{|\eta(\tau)|^6}{\Xi_{ij}}\right]^{q^2},
  \label{eq:Kleinvertexresult}
\end{equation}
where the kernel $\Xi_{ij}$ is given by
\begin{equation}
  \Xi_{ij}=\frac{\theta_1(x_{ij}\mid\tau)^2\theta_3(s\mid\tau)^2}
  {\theta_3(s+x_{ij}\mid\tau)\theta_3(s-x_{ij}\mid\tau)}.
  \label{eq:Xireal}
\end{equation}
The kernel $\Xi_{ij}$ is strictly positive for distinct endpoints and satisfies $\Xi_{ij}=\Xi_{ji}$ by the oddness of $\theta_1$ and the evenness of $\theta_3$. 

Let us consider the correlation function of an arbitrary number of vertex operators $\prod_i V_{q_i,q_i}(i)$ with $\sum_i q_i=0$. From the mode expansions Eq.~\eqref{eq:modeexpansion}, the momentum-dependent part of the vertex operator is $\exp[q_i(\alpha_0 y_i+\bar{\alpha}_0\bar y_i)]$. Since the crosscap state Eq.~\eqref{eq:explicitcrosscap} contains only zero-winding states, we have $\alpha_0=\bar{\alpha}_0=n/R$. The momentum sum in the normalized correlation function then takes the form
\begin{equation*}
  \frac{\displaystyle\sum_{n\in\mathbb Z}\exp\left[-\frac{\pi\beta n^2}{LR^2}+\frac{n}{R}\sum_i q_i(y_i+\bar y_i)\right]}{\displaystyle\sum_{n\in\mathbb Z}\exp\left(-\frac{\pi\beta n^2}{LR^2}\right)}.
\end{equation*}
Using the coordinates in Eq.~\eqref{eq:lorentzianpoints} and the charge neutrality condition, we find
\begin{equation}
  \sum_i q_i(y_i+\bar y_i)=\frac{4\pi}{L}\left(\frac{\beta}{4}+\ii t\right)\sum_i q_i=0.
  \label{eq:zerocancel}
\end{equation}
The momentum sum therefore cancels against the corresponding contribution to the Klein-bottle partition function.

Since the nonzero modes are Gaussian, the charge-neutral multipoint correlation function follows from Wick's theorem and the two-point function given in Eq.~\eqref{eq:Kleinvertexresult},
\begin{equation}
  \left\langle\prod_i V_{q_i,q_i}(i)\right\rangle_{\Klein}
  =\prod_{i<j}\left[\frac{\Xi_{ij}}{|\eta(\tau)|^6}\right]^{q_iq_j}.
  \label{eq:neutralvertex}
\end{equation}
\subsection{Fermionic negativity at finite circumference}

In each Fourier sector $k$, the ordinary and time-reversed replica moments correspond to the charge assignments $(q_k,-q_k,q_k,-q_k)$ and $(q_k,-q_k,\widetilde q_k,-\widetilde q_k)$, respectively. Applying Eq.~\eqref{eq:neutralvertex}, we obtain 
\begin{equation}
  \bigl\langle\cT_k(1)\bar{\cT}_k(2)\cT_k(3)\bar{\cT}_k(4)\bigr\rangle_{\Klein}
  =\left[\frac{|\eta(\tau)|^{12}}{\Xi_{12}\Xi_{34}}\frac{\Xi_{13}\Xi_{24}}{\Xi_{14}\Xi_{23}}\right]^{q_k^2},
  \label{eq:sectorordinary}
\end{equation}
and
\begin{equation}
  \bigl\langle\cT_k(1)\bar{\cT}_k(2)\widetilde{\cT}_k(3)\overline{\widetilde{\cT}}_k(4)\bigr\rangle_{\Klein}
  =\left[\frac{|\eta(\tau)|^6}{\Xi_{12}}\right]^{q_k^2}
  \left[\frac{|\eta(\tau)|^6}{\Xi_{34}}\right]^{\widetilde q_k^2}
  \left[\frac{\Xi_{13}\Xi_{24}}{\Xi_{14}\Xi_{23}}\right]^{q_k\widetilde q_k},
  \label{eq:sectorpartial}
\end{equation}
Taking the product over all Fourier sectors $k$ and using Eq.~\eqref{eq:sumdimensions}, the prefactors involving $\eta(\tau)$, $\Xi_{12}$, and $\Xi_{34}$ cancel out completely. The time dependence of the replica moments is encoded in the Klein-bottle cross ratio defined by
\begin{equation}
  \chi(t)=\frac{\Xi_{14}\Xi_{23}}{\Xi_{13}\Xi_{24}},
  \label{eq:klein_cross_ratio}
\end{equation}
The replica ratio then becomes
\begin{equation}
  \log\cR_{n_e}(t)=\sum_k(q_k^2-q_k\widetilde q_k)\log\chi(t).
  \label{eq:logRne}
\end{equation}
For the even replica index $n_e$, we use the standard sums $\sum_k k^2=n_e(n_e^2-1)/12$ and $\sum_k|k|=n_e^2/4$ over $k=-(n_e-1)/2,\ldots,(n_e-1)/2$ to obtain
\begin{equation}
  \sum_k(q_k^2-q_k\widetilde q_k)
  =\frac{2}{n_e^2}\sum_k k^2-\frac1{2n_e}\sum_k|k|
  =\frac{n_e^2-4}{24n_e}
  =\frac{\Delta_{n_e}^{(2)}}2,
  \label{eq:replicasum}
\end{equation}
where
\begin{equation}
  \Delta_{n_e}^{(2)}=\frac1{12}\left(n_e-\frac4{n_e}\right).
  \label{eq:Delta2}
\end{equation}
Here $\Delta_{n_e}^{(2)}=2\Delta_{n_e/2}$ is the scaling dimension of the composite twist field in the negativity replica formalism \cite{CCT2013,ShapourianRuggiero}, which emerges here directly from the Fourier charge sum. Substituting Eq.~\eqref{eq:replicasum} into Eq.~\eqref{eq:logRne} yields
\begin{equation}
  \log\cR_{n_e}(t)=\frac{\Delta_{n_e}^{(2)}}2\log\chi(t),\qquad n_e=2,4,\ldots.
  \label{eq:leadingchannel}
\end{equation}
Taking the replica limit $n_e\to1$ via Eq.~\eqref{eq:logneg} gives the exact CFT expression for the logarithmic negativity:
\begin{equation}
  \cE(t)=-\frac18\log\chi(t)
  =\frac18\log\frac{\Xi_{13}\Xi_{24}}{\Xi_{14}\Xi_{23}}.
  \label{eq:finiteNegativity}
\end{equation}
Equations~\eqref{eq:leadingchannel} and \eqref{eq:finiteNegativity} hold for arbitrary finite $\beta/L$. Because $\theta_3(s\mid\tau)$ has unit period in $s$, both quantities are invariant under $t\to t+L/2$. At $n_e=2$, $\Delta_2^{(2)}=0$ and Eq.~\eqref{eq:leadingchannel} correctly reproduces $\cR_2=1$.

It is instructive to compare Eq.~\eqref{eq:finiteNegativity} with the R\'enyi mutual information between $A_1$ and $A_2$. For the ordinary moments, let $n$ denote a general positive integer replica index, not necessarily even. The cyclic monodromy satisfies $P^n=(-1)^{n-1}\id$, with Fourier labels $k=-(n-1)/2,\ldots,(n-1)/2$, and the ordinary charge sum is $\Delta_n=(n-1/n)/12$. Dividing the ordinary four-point function by the product of the two single-interval partition functions removes all endpoint normalizations and gives
\begin{equation}
  \frac{\Tr\rho_A^n}{\Tr\rho_{A_1}^n\,\Tr\rho_{A_2}^n}
  =\chi(t)^{-\Delta_n}.
  \label{eq:MIratioCFT}
\end{equation}
Analytically continuing the ordinary replica expression to a general R\'enyi index $\alpha>0$ (with the limit understood at $\alpha=1$), we obtain the R\'enyi mutual information
\begin{equation}
  I^{(\alpha)}_{A_1:A_2}(t)
  \equiv S_\alpha(\rho_{A_1})+S_\alpha(\rho_{A_2})-S_\alpha(\rho_A)
  =-\frac{\alpha+1}{12\alpha}\log\chi(t).
  \label{eq:MIcft}
\end{equation}
Setting $\alpha=1/2$ and comparing with \eqref{eq:finiteNegativity}, we arrive at
\begin{equation}
  \cE(t)=\frac12 I^{(1/2)}_{A_1:A_2}(t).
  \label{eq:MIhalfCFT}
\end{equation}
This relation between logarithmic negativity and half-order R\'enyi mutual information was previously noted in the quasiparticle scaling limit of global quenches \cite{AlbaCalabreseNegativity}. For the crosscap quench considered here, it holds exactly at arbitrary finite $\beta/L$.

\subsection{Small-\texorpdfstring{$\beta$}{beta} limit}
Although the CFT result obtained in the previous subsection is exact for arbitrary $\beta/L$, its expression in terms of Jacobi theta functions does not provide a simple physical picture of the negativity dynamics. It is therefore instructive to consider two limiting cases, namely the small-$\beta$ and large-$\beta$ limits, in which the CFT result admits a clear physical interpretation. In this subsection, we focus on the small-$\beta$ limit and leave the large-$\beta$ limit to the next subsection.

We consider the regime in which the interval lengths and both separations between them are much larger than $\beta$,
\begin{equation}
  \beta\ll\ell_1,\ell_2,d,L-\ell_1-\ell_2-d.
  \label{eq:hierarchy}
\end{equation}
In this regime, the imaginary part of the modular parameter is small,
\begin{equation}
  \lambda = \operatorname{Im}\tau = \frac{\beta}{L} \ll 1.
  \label{eq:lambda}
\end{equation}
Applying the modular $S$-transformation (Poisson resummation) to the theta functions in Eq.~\eqref{eq:Xireal} yields
\begin{equation}
  \theta_3(z\mid\ii\lambda)
  = \lambda^{-1/2}\sum_{m\in\mathbb{Z}} \exp\!\left[-\frac{\pi}{\lambda}(z-m)^2\right],
  \label{eq:poisson3}
\end{equation}
and
\begin{equation}
  \theta_1(z\mid\ii\lambda)
  = \lambda^{-1/2}\sum_{m\in\mathbb{Z}} (-1)^m \exp\!\left[-\frac{\pi}{\lambda}\left(z - m - \frac{1}{2}\right)^2\right].
  \label{eq:poisson1}
\end{equation}
Further properties of the Jacobi theta functions are collected in Appendix~\ref{app:theta}.

For convenience, we write the kernel $\Xi_{ij}$ defined in Eq.~\eqref{eq:Xireal} as a function of the two dimensionless variables $z=x_{ij}$ and $s=2t/L$,
\begin{equation}
  \Xi(z,s)=\frac{\theta_1(z\mid\tau)^2\theta_3(s\mid\tau)^2}{\theta_3(s+z\mid\tau)\theta_3(s-z\mid\tau)}.
\end{equation}
From the parity and periodicity of the Jacobi theta functions, it follows that
\begin{equation}
  \Xi(z,s)=\Xi(-z,s)=\Xi(z+1,s),\qquad \Xi(z,s)=\Xi(z,-s)=\Xi(z,s+1).
\end{equation}
It is therefore sufficient to consider the domain $0<z\leq 1/2$ and $0\leq s\leq 1/2$. Within this domain, the leading asymptotic behavior of $\log\Xi(z,s)$ for $\lambda\ll1$ can be obtained by minimizing the quadratic functions in the exponents of \eqref{eq:poisson3} and \eqref{eq:poisson1}.
\begin{align}
  \log\Xi(z,s) &= -\log\lambda + \frac{\pi}{\lambda}\biggl[
  -2\left(z-\frac12\right)^2 -2s^2 +(s-z)^2
  \notag\\
  &\qquad\quad + \min\{(s+z)^2,(s+z-1)^2\}\biggr]+\cO(1)
  \notag\\
  &= -\log\lambda + \frac{2\pi}{\lambda}
  \left[\min\left\{z,\frac12-s\right\}-\frac14\right]+\cO(1).
\end{align}
In the first equality, the dominant integer $m$ in $\theta_3(s+z\mid\ii\lambda)$ switches from $m=0$ to $m=1$ across the line $s+z=1/2$. In the second equality, we have used the identity $\min\{a,b\}=a+\min\{0,b-a\}$, so that all quadratic terms cancel. Using the periodicity and reflection symmetries of $\Xi(z,s)$, we can extend the above result to arbitrary $s$ and to $0<z<1$ with $\min\{z,1-z\}\gg\lambda$ by replacing $z$ with $\min\{z,1-z\}$ and $1/2-s$ with $|1/2-(s\bmod 1)|$. Since $s=2t/L$, the latter can be written as $D(t)/L$, where $D(t)$ is the shortest distance along the circle between two quasiparticles that are initially located at antipodal points and propagate in opposite directions at unit speed:
\begin{equation}
  D(t)=\left|\frac{L}{2}-(2t\bmod L)\right|.
  \label{eq:Dcft}
\end{equation}
In terms of $D(t)$, the asymptotic kernel takes the compact form
\begin{equation}
  \log\Xi(z,t)=-\log\lambda+\frac{2\pi}{\lambda}
  \left[\min\left\{z,1-z,\frac{D(t)}{L}\right\}-\frac14\right]+\cO(1).
  \label{eq:Xiasymptotic}
\end{equation}
Near the switching points where two neighboring Gaussians have comparable magnitudes, their sum produces a smooth crossover over a time scale of order $\beta$, which is absorbed into the $\cO(1)$ remainder.

Inserting \eqref{eq:Xiasymptotic} into \eqref{eq:klein_cross_ratio}, all $z$-independent terms cancel and we obtain
\begin{equation}
  \log\chi(t)=-\frac{2\pi}{\beta}\,\ell_{12}(t)+\cO(1),
  \label{eq:chiasymptotic}
\end{equation}
where the effective overlap length $\ell_{12}(t)$ is given by
\begin{align}
  \ell_{12}(t)&=\max\bigl\{0,\min\{\ell_1,\ell_2,d+\ell_1+\ell_2-D(t),D(t)-d\}\bigr\}
  \notag\\
  &\quad+\max\bigl\{0,\min\{\ell_1,\ell_2,d+\ell_1+\ell_2+D(t)-L,L-D(t)-d\}\bigr\}.
  \label{eq:overlapminmax}
\end{align}
Geometrically, this expression can be understood as the sum of the overlap lengths between $A_1$ and the two shifted copies of $A_2$ on the circle:
\begin{equation}
  \ell_{12}(t)=\abs{A_1\cap(A_2-D(t))}+\abs{A_1\cap(A_2+D(t))},
  \label{eq:overlapgeometry}
\end{equation}
where the shifts are taken modulo $L$. The two terms correspond to the two possible ways of assigning the left-moving and right-moving partners of an antipodal pair to $A_1$ and $A_2$. The derivation of \eqref{eq:overlapminmax} and \eqref{eq:overlapgeometry} is given in Appendix~\ref{app:overlap}.

Substituting \eqref{eq:chiasymptotic} into \eqref{eq:leadingchannel} yields the leading behavior of the even replica moments,
\begin{equation}
  \log\cR_{n_e}(t) = -\frac{\pi\Delta_{n_e}^{(2)}}{\beta}\,\ell_{12}(t) + \cO(1),
  \label{eq:CFTmain}
\end{equation}
Substituting \eqref{eq:chiasymptotic} into \eqref{eq:finiteNegativity}, we obtain
\begin{equation}
  \cE(t)=\frac{\pi}{4\beta}\,\ell_{12}(t)+\cO(1).
  \label{eq:negativitymain}
\end{equation}
The leading contribution to $\cE(t)$ is piecewise linear in time, reflecting the time dependence of the overlap lengths in \eqref{eq:overlapgeometry}. Since $D(0)=L/2$, the leading negativity is already nonzero at $t=0$ whenever $A_1$ overlaps with the antipodal image of $A_2$. At finite $\beta$, the sharp corners are rounded over a time scale of order $\beta$, as described by the exact expression \eqref{eq:finiteNegativity}.

\subsection{Large-\texorpdfstring{$\beta$}{beta} limit: vacuum negativity and coherent oscillations}
\label{sec:largebeta}

Consider now the opposite limit $\beta/L\gg1$ at fixed circumference $L$. Since the conformal crosscap state \eqref{eq:explicitcrosscap} has a nonzero overlap with the CFT vacuum $\ket{0,0}$, imaginary-time evolution $\e^{-\beta H/4}$ projects the normalized initial state onto the ground state as $\beta/L\to\infty$. In this limit, the negativity approaches a time-independent ground-state value, with small time-dependent corrections coming from low-lying excited states.

Defining the nome $q=\e^{\ii\pi\tau}=\e^{-\pi\beta/L}\ll1$, we expand the Jacobi theta functions in powers of $q$:
\begin{align}
  \theta_1(z\mid\tau)&=2q^{1/4}\sin(\pi z)\bigl[1-q^2(1+2\cos(2\pi z))+\cO(q^6)\bigr],\\
  \theta_3(z\mid\tau)&=1+2q\cos(2\pi z)+\cO(q^4).
  \label{eq:largeBetaTheta}
\end{align}
For $0<z<1$, taking the logarithm of the above expansions gives
\begin{align}
  2\log\theta_1(z\mid\tau)
  &=\log\bigl[4q^{1/2}\sin^2(\pi z)\bigr]
  -2q^2[1+2\cos(2\pi z)]+\cO(q^4),
  \label{eq:largeBetaLogTheta1}\\
  \log\theta_3(z\mid\tau)
  &=2q\cos(2\pi z)-q^2[1+\cos(4\pi z)]+\cO(q^3).
  \label{eq:largeBetaLogTheta3}
\end{align}
Substituting these expansions into \eqref{eq:Xireal} and using $\cos(a+b)+\cos(a-b)=2\cos a\cos b$, we obtain
\begin{align}
  \log\Xi(z,t)&=\log\bigl[4q^{1/2}\sin^2(\pi z)\bigr]
  +4q\cos(2\pi s)[1-\cos(2\pi z)]
  \notag\\
  &\quad-2q^2\bigl[1+2\cos(2\pi z)
  +\cos(4\pi s)(1-\cos(4\pi z))\bigr]+\cO(q^3).
  \label{eq:largeBetaXi}
\end{align}
At leading order $q^0$, the $z$-independent prefactors cancel in the cross ratio \eqref{eq:klein_cross_ratio}, yielding the ground-state logarithmic negativity of two disjoint intervals on a circle of circumference $L$:
\begin{equation}
  \cE_{\mathrm{vac}}=\frac14\log
  \frac{\sin\frac{\pi(\ell_1+d)}{L}\,\sin\frac{\pi(\ell_2+d)}{L}}
  {\sin\frac{\pi d}{L}\,\sin\frac{\pi(\ell_1+\ell_2+d)}{L}}.
  \label{eq:vacuumNegativity}
\end{equation}
Taking $L\to\infty$ at fixed interval lengths $\ell_1,\ell_2$ and separation $d$, \eqref{eq:vacuumNegativity} reduces to
\begin{equation}
  \cE_{\mathrm{vac}}=\frac14\log\frac{(\ell_1+d)(\ell_2+d)}{d(\ell_1+\ell_2+d)},
  \label{eq:vacuumNegativityLine}
\end{equation}
which matches the known ground-state negativity on an infinite line \cite{Shapourian,ShapourianRuggiero}. Note that taking $\beta\to\infty$ first and then $L\to\infty$ probes the zero-temperature ground state, whereas taking $L\to\infty$ at fixed $\beta$ probes the finite-temperature quench regime of the previous subsection.

To obtain the corrections to the vacuum negativity, we substitute \eqref{eq:largeBetaXi} into \eqref{eq:finiteNegativity}. The four endpoint-dependent cosine terms can be simplified using the identity
\begin{align}
  &\cos(2m\pi x_{31})+\cos(2m\pi x_{42})
  -\cos(2m\pi x_{41})-\cos(2m\pi x_{32})
  \notag\\
  &\qquad=4\sin\frac{m\pi\ell_1}{L}
  \sin\frac{m\pi\ell_2}{L}
  \cos\frac{m\pi(2d+\ell_1+\ell_2)}{L}.
  \label{eq:largeBetaTrigIdentity}
\end{align}
Using this identity for $m=1$ and $m=2$, we obtain the expansion of the logarithmic negativity up to order $q^2$:
\begin{align}
  \cE(t)=\cE_{\mathrm{vac}}
  &-2\left(q\cos\frac{4\pi t}{L}+q^2\right)
  \sin\frac{\pi\ell_1}{L}
  \sin\frac{\pi\ell_2}{L}
  \cos\frac{\pi(2d+\ell_1+\ell_2)}{L}
  \notag\\
  &+q^2\sin\frac{2\pi\ell_1}{L}
  \sin\frac{2\pi\ell_2}{L}
  \cos\frac{2\pi(2d+\ell_1+\ell_2)}{L}
  \cos\frac{8\pi t}{L}
  +\cO(q^3).
  \label{eq:largeBetaNegativity}
\end{align}
In this regime, the leading time dependence of the negativity is harmonic rather than piecewise linear. The harmonic time dependence in \eqref{eq:largeBetaNegativity} can be understood from the low-lying excitations in the crosscap state. Since the left- and right-moving oscillators appear in pairs in \eqref{eq:explicitcrosscap}, the lowest oscillator excitation is $\alpha_{-1}\bar{\alpha}_{-1}\ket{0,0}$, with an excitation energy $\Delta E=4\pi/L$ above the vacuum. The imaginary-time evolution suppresses its amplitude relative to the vacuum by $\e^{-\beta\Delta E/4}=\e^{-\pi\beta/L}$. Under subsequent real-time evolution, the relative phase between the two states is $\e^{-\ii\Delta E t}$. Their coherent contribution to the replica correlation functions thus accounts for both the amplitude and the frequency of the leading oscillation in \eqref{eq:largeBetaNegativity}. Although the zero-mode states $\ket{\pm1,0}$ have a lower excitation energy $2\pi/L$, the zero-mode contribution cancels from the normalized charge-neutral correlation functions and hence does not affect the negativity.

The sign of the leading harmonic in \eqref{eq:largeBetaNegativity} depends on the separation $d+(\ell_1+\ell_2)/2$ between the midpoints of the two intervals. When the circular distance between the midpoints of the two intervals is $L/4$, the term of order $q$ in \eqref{eq:largeBetaNegativity} vanishes, and the leading oscillation has a period of $L/4$ and an amplitude of order $q^2$. In fact, for this interval geometry, the shift $s\to s+1/2$ simply exchanges the theta-function factors in the Klein-bottle cross ratio \eqref{eq:klein_cross_ratio}. Thus, the negativity is invariant under $t\to t+L/4$ for arbitrary $\beta/L$.

\section{Quasiparticle interpretation}
\label{sec:qp}

The small-$\beta$ result \eqref{eq:negativitymain} admits a simple interpretation in terms of entangled quasiparticle pairs. Unlike in a conventional global quench, where the two quasiparticles of each pair originate from the same spatial point, in a crosscap quench they originate from antipodal points on the circle. In this section, we derive the negativity dynamics within the quasiparticle picture \cite{CalabreseCardy2006,AlbaCalabresePNAS,AlbaCalabreseSciPost,MurcianoAlbaCalabrese}, starting from a microscopic free-fermion model and retaining the full lattice dispersion.

\subsection{Exact momentum-space pair factorization}

We consider a nearest-neighbor hopping model of spinless fermions on a ring, whose low-energy limit at half filling is the free Dirac CFT studied in the previous sections. We set the lattice spacing to unity ($a=1$), so that the circumference $L=2N$ coincides with the number of lattice sites. The Hamiltonian is given by \cite{ChenTPQ}
\begin{equation}
  H = -2J\sum_{j=1}^{2N}\bigl(c_j^\dagger c_{j+1} + c_{j+1}^\dagger c_j\bigr),
  \qquad
  c_{j+2N} = -c_j,
  \label{eq:Hlatqp}
\end{equation}
where $c_j$ and $c_j^\dagger$ are lattice fermion operators obeying $\{c_i,c_j^\dagger\}=\delta_{ij}$, and antiperiodic boundary conditions are imposed so that $k=0$ and $k=\pi$ are excluded and every mode $k$ pairs uniquely with $-k$. Using the discrete Fourier transform $c_j = \frac{1}{\sqrt{2N}}\sum_k \e^{\ii kj} c_k$, the allowed lattice momenta are
\begin{equation}
  k = \frac{\pi}{N}\left(m + \frac{1}{2}\right),
  \qquad m \in \{-N, \ldots, N-1\},
  \label{eq:APBC}
\end{equation}
and the single-particle energy dispersion and group velocity are
\begin{equation}
  \epsilon_k = -4J\cos k,
  \qquad
  v(k) = \frac{\dd \epsilon_k}{\dd k} = 4J\sin k.
  \label{eq:dispersion}
\end{equation}
At half filling, the Fermi points are $k_F = \pm\pi/2$ and the Fermi velocity is $\vf = v(\pi/2) = 4J$. To match the Neveu--Schwarz sector of the continuum Dirac theory, we take $N$ to be even, so that $L$ is a multiple of four and neither Fermi point is an allowed lattice momentum.

To test the CFT predictions, we consider the lattice realization of the conformal crosscap state \eqref{eq:explicitcrosscap}, given by \cite{CaetanoKomatsu,YonetaTPS,ChenTPQ} 
\begin{equation}
  \ket{\cC} = 2^{-N/2}\prod_{j=1}^{N}\bigl(1 + c_j^\dagger c_{j+N}^\dagger\bigr)\ket{0},
  \label{eq:latticecrosscap}
\end{equation}
where $\ket{0}$ is the empty fermion vacuum. Because $(c_j^\dagger c_{j+N}^\dagger)^2 = 0$ and fermion bilinears on disjoint site pairs commute, we can rewrite the product as an exponential and transform to momentum space:
\begin{equation}
  \sum_{j=1}^{N} c_j^\dagger c_{j+N}^\dagger
  = \frac{1}{2}\sum_{j=1}^{2N} c_j^\dagger c_{j+N}^\dagger
  = \sum_{0 < k < \pi} \e^{\ii kN}\, c_k^\dagger c_{-k}^\dagger,
  \label{eq:pairphase}
\end{equation}
where the first equality follows from antiperiodic boundary conditions and fermionic anticommutation. Re-expanding the exponential in momentum space shows that the time-evolved crosscap thermal pure state \eqref{eq:introstate} factorizes into an exact BCS product over positive momenta \cite{ChenTPQ}:
\begin{equation}
  \ket{\Psi_\beta(t)} = \prod_{0 < k < \pi}
  \left[u_k(\beta)+v_k(\beta)\,\e^{-2\ii \epsilon_k t}c_k^\dagger c_{-k}^\dagger\right]\ket{0},
  \label{eq:exactBCS}
\end{equation}
with Bogoliubov coefficients
\begin{equation*}
  u_k(\beta) = \frac{1}{\sqrt{1+\e^{-\beta \epsilon_k}}},
  \qquad
  v_k(\beta) = \frac{\e^{\ii kN}\e^{-\beta \epsilon_k/2}}{\sqrt{1+\e^{-\beta \epsilon_k}}}.
\end{equation*}
The average occupation number of either mode in a $(k,-k)$ pair is therefore the Fermi--Dirac distribution at inverse temperature $\beta$:
\begin{equation}
  n_k = |v_k(\beta)|^2 = \bra{\Psi_\beta(t)} c_k^\dagger c_k \ket{\Psi_\beta(t)} = \frac{1}{1 + \e^{\beta \epsilon_k}}.
  \label{eq:pk}
\end{equation}
The parameter $\beta$ sets the occupation weights $n_k$ and broadens the initial spatial correlations around antipodal sites. In the continuum regime $a\ll\vf\beta\ll L$, the spatial width of these correlations is of order $\vf\beta$, as seen from the momentum profile of the anomalous correlator in Appendix~\ref{app:correlators}. When $a\ll\vf\beta\ll\ell_1,\ell_2,d,L-\ell_1-\ell_2-d$, this correlation width is negligible compared with all geometric lengths, so we may treat the two quasiparticles of each pair as originating from sharp antipodal points $x$ and $x+L/2$.

\subsection{Ballistic trajectories and periodic interval overlap}

We label each entangled pair by its positive momentum $k \in (0,\pi)$. In the ballistic scaling picture, the two partners of an entangled pair initially located at $x$ and $x+L/2$ propagate with opposite group velocities $\pm v(k)$ around the circle:
\begin{equation}
  x^+(t) = \bigl[x + v(k)t\bigr]_L,
  \qquad
  x^-(t) = \bigl[x + L/2 - v(k)t\bigr]_L,
  \label{eq:trajectories}
\end{equation}
where $[y]_L \equiv y \bmod L \in [0,L)$. At time $t$, the shorter circular distance between the two partners is
\begin{equation}
  D_k(t)=\left|\frac{L}{2}-(2v(k)t\bmod L)\right|.
  \label{eq:Dk}
\end{equation}
For a fixed momentum $k$, summing over the two orientations in which one partner lies in $A_1$ and the other lies in $A_2$ gives the total spatial measure of shared pair origins:
\begin{equation}
  \ell_{12}(k,t)=\abs{A_1\cap(A_2-D_k(t))}+\abs{A_1\cap(A_2+D_k(t))},
  \label{eq:sharedlength}
\end{equation}
where all shifts are evaluated modulo $L$. Folding the signed displacement between $x^+(t)$ and $x^-(t)$ into the shorter circular distance $D_k(t)$ simply exchanges the two terms when the separation crosses $L/2$, leaving their sum unchanged. For the general interval configuration \eqref{eq:placedintervals}, $\ell_{12}(k,t)$ is given explicitly by \eqref{eq:overlapminmax} with $D(t)$ replaced by $D_k(t)$. The circular overlap automatically incorporates repeated windings of the quasiparticle trajectories around the ring. In the linear-dispersion limit $v(k)\to\vf$, we have $D_k(t)\to D(\vf t)$ and $\ell_{12}(k,t)\to\ell_{12}(\vf t)$, recovering the CFT overlap function.

\subsection{Single-pair fermionic negativity weight}

Each factor in the product state \eqref{eq:exactBCS} has the two-mode Schmidt decomposition
\begin{equation}
  \ket{\psi_k}=\sqrt{1-n_k}\ket{0_k0_{-k}}+
  \e^{\ii kN-2\ii\epsilon_k t}\sqrt{n_k}\ket{1_k1_{-k}},
  \label{eq:pairstate}
\end{equation}
where $\ket{0_k0_{-k}}$ and $\ket{1_k1_{-k}}$ denote the unoccupied and doubly occupied pair states. Within the quasiparticle picture, the negativity between the two partners gives the contribution of a single pair when its partners lie in different intervals $A_1$ and $A_2$. To calculate this contribution, we apply partial time reversal to the second mode of the pair, which we take to have momentum $-k$.

Writing $\varphi_k=kN-2\epsilon_k t$, the density matrix $\rho_k=\ket{\psi_k}\bra{\psi_k}$ in the occupation-number basis $\{\ket{00},\ket{01},\ket{10},\ket{11}\}$ is given by
\begin{equation}
  \rho_k=
  \begin{pmatrix}
    1-n_k & 0 & 0 & \e^{-\ii\varphi_k}\sqrt{n_k(1-n_k)}\\
    0 & 0 & 0 & 0\\
    0 & 0 & 0 & 0\\
    \e^{\ii\varphi_k}\sqrt{n_k(1-n_k)} & 0 & 0 & n_k
  \end{pmatrix}.
  \label{eq:pairDensityMatrix}
\end{equation}
Let us first consider the diagonal terms. Writing $c_{-k}=(\gamma_{-k,1}+\ii\gamma_{-k,2})/2$, the occupation-number operator of the second mode can be expressed in terms of Majorana operators as
\begin{equation}
  c_{-k}^\dagger c_{-k}
  =\frac12(1+\ii\gamma_{-k,1}\gamma_{-k,2}).
  \label{eq:pairNumberMajorana}
\end{equation}
According to \eqref{eq:PTRdefinition}, the Majorana bilinear $\gamma_{-k,1}\gamma_{-k,2}$ acquires a factor of $\ii^2=-1$ under partial time reversal. Thus,
\begin{equation}
  (c_{-k}^\dagger c_{-k})^{\PTR}
  =\frac12(1-\ii\gamma_{-k,1}\gamma_{-k,2})
  =1-c_{-k}^\dagger c_{-k}.
  \label{eq:pairNumberPTR}
\end{equation}
Since the projectors onto the unoccupied and occupied states of the second mode are $1-c_{-k}^\dagger c_{-k}$ and $c_{-k}^\dagger c_{-k}$, respectively, partial time reversal interchanges these two projectors:
\begin{align}
  (\ket{0}\bra{0})^{\PTR}&=\ket{1}\bra{1},
  \notag\\
  (\ket{1}\bra{1})^{\PTR}&=\ket{0}\bra{0}.
  \label{eq:singleModePTR}
\end{align}
The diagonal terms of $\rho_k$ therefore transform as
\begin{align}
  (\ket{00}\bra{00})^{\PTR}&=\ket{01}\bra{01},
  \notag\\
  (\ket{11}\bra{11})^{\PTR}&=\ket{10}\bra{10}.
  \label{eq:pairPTRdiagonal}
\end{align}

We next consider the off-diagonal terms, which can be written as
\begin{equation}
  \ket{11}\bra{00}=c_k^\dagger c_{-k}^\dagger,
  \qquad
  \ket{00}\bra{11}=c_{-k}c_k.
  \label{eq:pairOffDiagonal}
\end{equation}
Each term in the Majorana expansion of these two bilinears contains exactly one Majorana operator belonging to the second mode. According to \eqref{eq:PTRdefinition}, both off-diagonal terms therefore acquire a factor of $\ii$:
\begin{align}
  (\ket{11}\bra{00})^{\PTR}&=\ii\ket{11}\bra{00},
  \notag\\
  (\ket{00}\bra{11})^{\PTR}&=\ii\ket{00}\bra{11}.
  \label{eq:pairPTRoffdiagonal}
\end{align}
Combining \eqref{eq:pairPTRdiagonal} and \eqref{eq:pairPTRoffdiagonal}, we obtain
\begin{equation}
  \rho_k^{\PTR}=
  \begin{pmatrix}
    0 & 0 & 0 & \ii\e^{-\ii\varphi_k}\sqrt{n_k(1-n_k)}\\
    0 & 1-n_k & 0 & 0\\
    0 & 0 & n_k & 0\\
    \ii\e^{\ii\varphi_k}\sqrt{n_k(1-n_k)} & 0 & 0 & 0
  \end{pmatrix}.
  \label{eq:pairPTRmatrix}
\end{equation}
Both off-diagonal elements acquire the same factor of $\ii$, so that $\rho_k^{\PTR}$ is in general no longer Hermitian. To calculate its singular values, we consider the product
\begin{equation}
  \rho_k^{\PTR}(\rho_k^{\PTR})^\dagger=
  \begin{pmatrix}
    n_k(1-n_k) & 0 & 0 & 0\\
    0 & (1-n_k)^2 & 0 & 0\\
    0 & 0 & n_k^2 & 0\\
    0 & 0 & 0 & n_k(1-n_k)
  \end{pmatrix}.
  \label{eq:pairPTRproduct}
\end{equation}
Taking the square roots of its eigenvalues gives the singular values of $\rho_k^{\PTR}$:
\begin{equation}
  \left\{1-n_k,\ n_k,\ \sqrt{n_k(1-n_k)},\ \sqrt{n_k(1-n_k)}\right\}.
  \label{eq:pairPTRspectrum}
\end{equation}
Note that the time-dependent phase $\varphi_k$ cancels in \eqref{eq:pairPTRproduct}, so the negativity of an individual quasiparticle pair is independent of time.

For any even integer $n_e$, the single-pair replica moment is therefore
\begin{align}
  r_{n_e}(k)
  &=\Tr\bigl[(\rho_k^{\PTR}(\rho_k^{\PTR})^\dagger)^{n_e/2}\bigr]
  \notag\\
  &=(1-n_k)^{n_e}+n_k^{n_e}+2[n_k(1-n_k)]^{n_e/2}
  \notag\\
  &=\left[n_k^{n_e/2}+(1-n_k)^{n_e/2}\right]^2,
  \label{eq:rnpair}
\end{align}
while $\Tr\rho_k^{n_e}=1$ because $\rho_k$ is pure. Taking the replica limit $n_e\to1$, we obtain the logarithmic negativity of a single shared pair:
\begin{align}
  \log\Tr\sqrt{\rho_k^{\PTR}(\rho_k^{\PTR})^\dagger}
  &=2\log\left(\sqrt{n_k}+\sqrt{1-n_k}\right)
  \notag\\
  &=\log\left[1+2\sqrt{n_k(1-n_k)}\right].
  \label{eq:pairneg}
\end{align}
As expected, the negativity content of a single quasiparticle pair coincides with its R\'enyi entropy of order $1/2$, since the conventional and fermionic logarithmic negativities agree for bipartite pure states \cite{Shapourian,AlbaCalabreseNegativity}.

Within the quasiparticle picture, the replica ratio $\cR_{n_e}$ factorizes into contributions from independent entangled pairs. Pairs with neither partner in $A$ are traced out. If only one partner lies in $A$, both the numerator and denominator contain the same single-mode factor $n_k^{n_e}+(1-n_k)^{n_e}$, which cancels out. If both partners lie in the same interval ($A_1$ or $A_2$), partial time reversal acts either on neither mode or on both modes, leaving the singular values of $\rho_k$ unchanged. Thus, only pairs with one partner in $A_1$ and the other in $A_2$ contribute to $\cR_{n_e}$, each giving the factor $r_{n_e}(k)$ in \eqref{eq:rnpair}. Taking the logarithm, we have
\begin{equation}
  \log\cR_{n_e}^{\mathrm{QP}}(t)
  =\sum_{\text{shared pairs}}\log r_{n_e}(k).
  \label{eq:QPsum}
\end{equation}

To count the shared pairs, we introduce the indicator function $\mathbf{1}_{A_i}(y)$, which is equal to one for $y\in A_i$ and zero otherwise. For a pair with momentum $k$ and initial positions $x$ and $x+L/2$, its trajectories are given by \eqref{eq:trajectories}. Integrating over the initial position $x$ and summing over the two possible ways in which the partners are shared between $A_1$ and $A_2$, we obtain
\begin{align}
  \ell_{12}(k,t)
  =\int_0^L\dd x\,\bigl[
  &\mathbf{1}_{A_1}(x^+(t))\mathbf{1}_{A_2}(x^-(t))
  \notag\\
  &+\mathbf{1}_{A_2}(x^+(t))\mathbf{1}_{A_1}(x^-(t))
  \bigr],
  \label{eq:sharedlengthindicator}
\end{align}
Changing the integration variable from $x$ to $y=x^+(t)$ and using $x^-(t)=[y+\delta_k(t)]_L$, where $\delta_k(t)=L/2-2v(k)t$, the two terms in \eqref{eq:sharedlengthindicator} give the overlap lengths $\abs{A_1\cap(A_2-\delta_k(t))}$ and $\abs{A_1\cap(A_2+\delta_k(t))}$, respectively. Since $\delta_k(t)\equiv\pm D_k(t)\pmod L$, their sum coincides with \eqref{eq:sharedlength}. The number of quasiparticle pairs with momenta in the range $[k,k+\dd k]$ is $L\dd k/(2\pi)$. Since their initial positions are uniformly distributed along the circle, the fraction of these pairs shared between $A_1$ and $A_2$ is $\ell_{12}(k,t)/L$. Hence, \eqref{eq:QPsum} becomes
\begin{equation}
  \log\cR_{n_e}^{\mathrm{QP}}(t)
  =\int_0^\pi\frac{\dd k}{2\pi}\,\ell_{12}(k,t)\log r_{n_e}(k).
  \label{eq:QPfull}
\end{equation}
Taking the replica limit $n_e\to1$ gives the quasiparticle prediction for the logarithmic negativity:
\begin{equation}
  \cE^{\mathrm{QP}}(t)=\int_0^\pi\frac{\dd k}{2\pi}\,\ell_{12}(k,t)
  \log\left[1+2\sqrt{n_k(1-n_k)}\right].
  \label{eq:QPneg}
\end{equation}

\subsection{Low-energy limit and agreement with CFT}

To recover the CFT results \eqref{eq:CFTmain} and \eqref{eq:negativitymain} from the quasiparticle expressions \eqref{eq:QPfull} and \eqref{eq:QPneg}, we consider the low-energy regime $\vf\beta\gg1$, in which the quasiparticle weights are concentrated near the Fermi points. Near the positive Fermi point $k_F=\pi/2$, the dispersion relation can be approximated as $\epsilon_k\simeq\vf(k-k_F)$. In this approximation, all quasiparticles propagate with the same speed $\vf$, so that $\ell_{12}(k,t)$ reduces to $\ell_{12}(\vf t)$ and can be taken outside the momentum integrals in \eqref{eq:QPfull} and \eqref{eq:QPneg}.

Changing variables to $\xi=\beta\vf(k-k_F)$, the occupation number in the linear-dispersion approximation becomes
\begin{equation}
  n_k=\frac{\e^{-\xi}}{1+\e^{-\xi}},
  \qquad
  1-n_k=\frac{1}{1+\e^{-\xi}}.
  \label{eq:linearOccupation}
\end{equation}
Substituting \eqref{eq:linearOccupation} into \eqref{eq:rnpair}, we obtain
\begin{equation}
  r_{n_e}(\xi)=\frac{(1+\e^{-n_e\xi/2})^2}{(1+\e^{-\xi})^{n_e}}.
  \label{eq:rnpairxi}
\end{equation}
Taking the logarithm gives
\begin{equation}
  -\log r_{n_e}(\xi)=n_e\log(1+\e^{-\xi})-2\log(1+\e^{-n_e\xi/2}).
  \label{eq:logr}
\end{equation}
Since $n_k(-\xi)=1-n_k(\xi)$, the function $r_{n_e}(\xi)$ is even in $\xi$.

Using the standard Fermi integral
\begin{equation}
  \int_0^\infty\dd\xi\,\log(1+\e^{-a\xi})=\frac{\pi^2}{12a},\qquad a>0,
  \label{eq:Fermiintegral}
\end{equation}
we evaluate the momentum integral as
\begin{align}
  -\int_0^\pi\frac{\dd k}{2\pi}\log r_{n_e}(k)
  &\simeq\frac1{\pi\beta\vf}\int_0^\infty\dd\xi\,[n_e\log(1+\e^{-\xi})-2\log(1+\e^{-n_e\xi/2})]
  \notag\\
  &=\frac{\pi}{12\beta\vf}\left(n_e-\frac4{n_e}\right)
  =\frac{\pi\Delta_{n_e}^{(2)}}{\beta\vf}.
  \label{eq:pairintegral}
\end{align}
Multiplying by $\ell_{12}(\vf t)$ reproduces the CFT scaling formula \eqref{eq:CFTmain} once the Fermi velocity is restored ($\beta\mapsto\vf\beta$ and $t\mapsto\vf t$). Similarly, for the logarithmic negativity weight we find
\begin{align}
  \int_0^\pi\frac{\dd k}{2\pi}\log\left[1+2\sqrt{n_k(1-n_k)}\right]
  &\simeq\frac1{\pi\beta\vf}\int_0^\infty\dd\xi\,[2\log(1+\e^{-\xi/2})-\log(1+\e^{-\xi})]
  \notag\\
  &=\frac{\pi}{4\beta\vf},
  \label{eq:Eweightintegral}
\end{align}
which matches \eqref{eq:negativitymain}. Within the same quasiparticle framework, each shared pair contributes twice its negativity to the R\'enyi mutual information of order $1/2$ \cite{AlbaCalabreseNegativity}:
\begin{equation}
  \cE^{\mathrm{QP}}(t)=\frac12 I^{(1/2),\mathrm{QP}}_{A_1:A_2}(t),
  \label{eq:MIhalf}
\end{equation}
recovering the CFT identity \eqref{eq:MIhalfCFT} at leading order in the ballistic scaling limit.

The validity of the quasiparticle picture depends on the scale separation between the initial antipodal correlation length $\vf\beta$ and the interval lengths and both separations between them. Once $\vf\beta$ becomes comparable to $L$, the initial correlations are no longer localized near antipodal points, and counting pointlike shared pairs breaks down even though the momentum-space BCS factorization \eqref{eq:exactBCS} remains exact. For $\vf\beta/L\gg1$, the negativity is instead governed by the ground-state contribution and low-energy coherent oscillations described in Section~\ref{sec:largebeta}.

\section{Exact Gaussian lattice formulation}
\label{sec:lattice}

Because the lattice Hamiltonian \eqref{eq:Hlatqp} is quadratic in fermion operators and the initial state is Gaussian, the time-evolved state $\ket{\Psi_\beta(t)}$ remains Gaussian at all times. Since fermionic partial time reversal preserves Gaussianity and $\rho_\times$ is a normalized product of two Gaussian operators, both the even replica moments $\cR_{n_e}(t)$ and the logarithmic negativity $\cE(t)$ can be computed directly from two-point covariance matrices without constructing the full many-body reduced density matrix \cite{Peschel2003,PeschelEisler,Shapourian,ShapourianRyuFinite}. Related correlation-matrix techniques for disjoint blocks have also been developed for spin chains, where one must carefully distinguish between spin and fermionic reduced density matrices \cite{FagottiCalabrese}.

\subsection{Majorana covariance matrix and time evolution}

We introduce $4N$ Hermitian Majorana operators on the $2N$-site lattice:
\begin{equation}
  \gamma_{2j-1} = c_j + c_j^\dagger,
  \qquad
  \gamma_{2j} = \ii(c_j^\dagger - c_j),
  \qquad
  \{\gamma_a, \gamma_b\} = 2\delta_{ab},
  \label{eq:Majoranas}
\end{equation}
for $j = 1,2,\ldots,2N$. Any fermionic Gaussian state $\rho$ is uniquely specified by its real, antisymmetric $4N \times 4N$ covariance matrix
\begin{equation}
  \Gamma_{ab} = \frac{\ii}{2}\Tr\bigl(\rho[\gamma_a,\gamma_b]\bigr),
  \qquad
  \Gamma^{\mathsf{T}} = -\Gamma.
  \label{eq:Gammadef}
\end{equation}
For any pure Gaussian state, $\Gamma^2 = -\id_{4N}$, where $\id_{4N}$ is the $4N\times 4N$ identity matrix. On the bare lattice crosscap state \eqref{eq:latticecrosscap} (at $\beta=0$ and $t=0$), the normal and anomalous two-point correlation matrices are
\begin{equation}
  C_{ij}(0)\equiv\bra{\cC}c_i^\dagger c_j\ket{\cC} = \frac{1}{2}\delta_{ij},
  \qquad
  F_{ij}(0)\equiv\bra{\cC}c_i c_j\ket{\cC} = \frac{1}{2}\bigl(\delta_{i, j+N} - \delta_{j, i+N}\bigr),
  \label{eq:crosscapcorrelators}
\end{equation}
so the initial covariance matrix $\Gamma_{\cC}$ couples each site $j$ strictly to its antipodal site $j+N$.

Writing the quadratic Hamiltonian \eqref{eq:Hlatqp} in terms of the Majorana vector $\bm{\gamma}=(\gamma_1,\ldots,\gamma_{4N})^{\mathsf{T}}$,
\begin{equation}
  H = \sum_{i,j=1}^{2N} h_{ij}c_i^\dagger c_j = \frac{\ii}{4}\bm{\gamma}^{\mathsf{T}} \mathcal{H} \bm{\gamma} + E_0,
  \qquad
  \mathcal{H}^{\mathsf{T}} = -\mathcal{H},
  \label{eq:MajoranaH}
\end{equation}
where $h_{ij}$ is the $2N\times 2N$ single-particle hopping matrix, $E_0$ is a constant energy shift, and $\mathcal{H}=\mathbf{h}\otimes(\ii\sigma_y)$ in the site-ordered Majorana basis with Pauli matrix $\sigma_y$. The normalized Euclidean evolution $\rho(\tau_{\mathrm{E}}) = \e^{-\tau_{\mathrm{E}} H}\rho(0)\e^{-\tau_{\mathrm{E}} H}/\Tr[\e^{-2\tau_{\mathrm{E}} H}\rho(0)]$ generates a matrix Riccati differential equation for $\Gamma(\tau_{\mathrm{E}})$ \cite{ChenTPQ}:
\begin{equation}
  \frac{\dd\Gamma}{\dd\tau_{\mathrm{E}}} = -\mathcal{H} - \Gamma \mathcal{H} \Gamma,
  \qquad
  \Gamma(0) = \Gamma_{\cC}.
  \label{eq:Riccati}
\end{equation}
Using the fractional-linear substitution $\Gamma(\tau_{\mathrm{E}}) = U(\tau_{\mathrm{E}})V(\tau_{\mathrm{E}})^{-1}$, where the auxiliary matrices satisfy $U' = -\mathcal{H}V$ and $V' = \mathcal{H}U$ with initial conditions $U(0) = \Gamma_{\cC}$ and $V(0) = \id_{4N}$, we obtain the covariance matrix of the crosscap thermal pure state at $\tau_{\mathrm{E}} = \beta/4$:
\begin{equation}
  \Gamma_\beta \equiv \Gamma(\beta/4)
  = \bigl[\cos(\mathcal{H}\beta/4)\Gamma_{\cC} - \sin(\mathcal{H}\beta/4)\bigr]\bigl[\sin(\mathcal{H}\beta/4)\Gamma_{\cC} + \cos(\mathcal{H}\beta/4)\bigr]^{-1}.
  \label{eq:Riccatisolution}
\end{equation}
An equivalent, explicitly diagonalized Fourier representation of $\Gamma_\beta$ and $\Gamma(t)$ is given in Appendix~\ref{app:correlators}. Subsequent real-time unitary evolution acts as an orthogonal rotation,
\begin{equation}
  \Gamma(t) = \e^{\mathcal{H}t}\Gamma_\beta\e^{-\mathcal{H}t},
  \label{eq:Gammatime}
\end{equation}
which preserves antisymmetry $\Gamma(t)^{\mathsf{T}} = -\Gamma(t)$ and purity $\Gamma(t)^2 = -\id_{4N}$.

For the disjoint subsystem $A = A_1 \cup A_2$ containing $\ell_A = \ell_1 + \ell_2$ lattice sites ($a=1$), tracing out the complement $\bar{A}$ simply restricts $\Gamma(t)$ to the $2\ell_A \times 2\ell_A$ principal submatrix $\Gamma_A(t)$ supported on $A$. Bringing $\Gamma_A(t)$ into real Schur canonical form via an orthogonal transformation $Q \in SO(2\ell_A)$,
\begin{equation}
  Q\,\Gamma_A(t)\,Q^{\mathsf{T}}
  = \bigoplus_{j=1}^{\ell_A} \begin{pmatrix} 0 & \nu_j \\ -\nu_j & 0 \end{pmatrix},
  \qquad \abs{\nu_j} \le 1,
  \label{eq:canonicalGamma}
\end{equation}
yields the ordinary R\'enyi moments directly in terms of the canonical eigenvalues $\{\nu_j\}$ \cite{PeschelEisler}:
\begin{equation}
  \Tr\bigl[\rho_A(t)^n\bigr] = \prod_{j=1}^{\ell_A}\left[\left(\frac{1+\nu_j}{2}\right)^n + \left(\frac{1-\nu_j}{2}\right)^n\right].
  \label{eq:ordinarymoment}
\end{equation}

\begin{figure}[H]
  \centering
  \includegraphics[width=16cm]{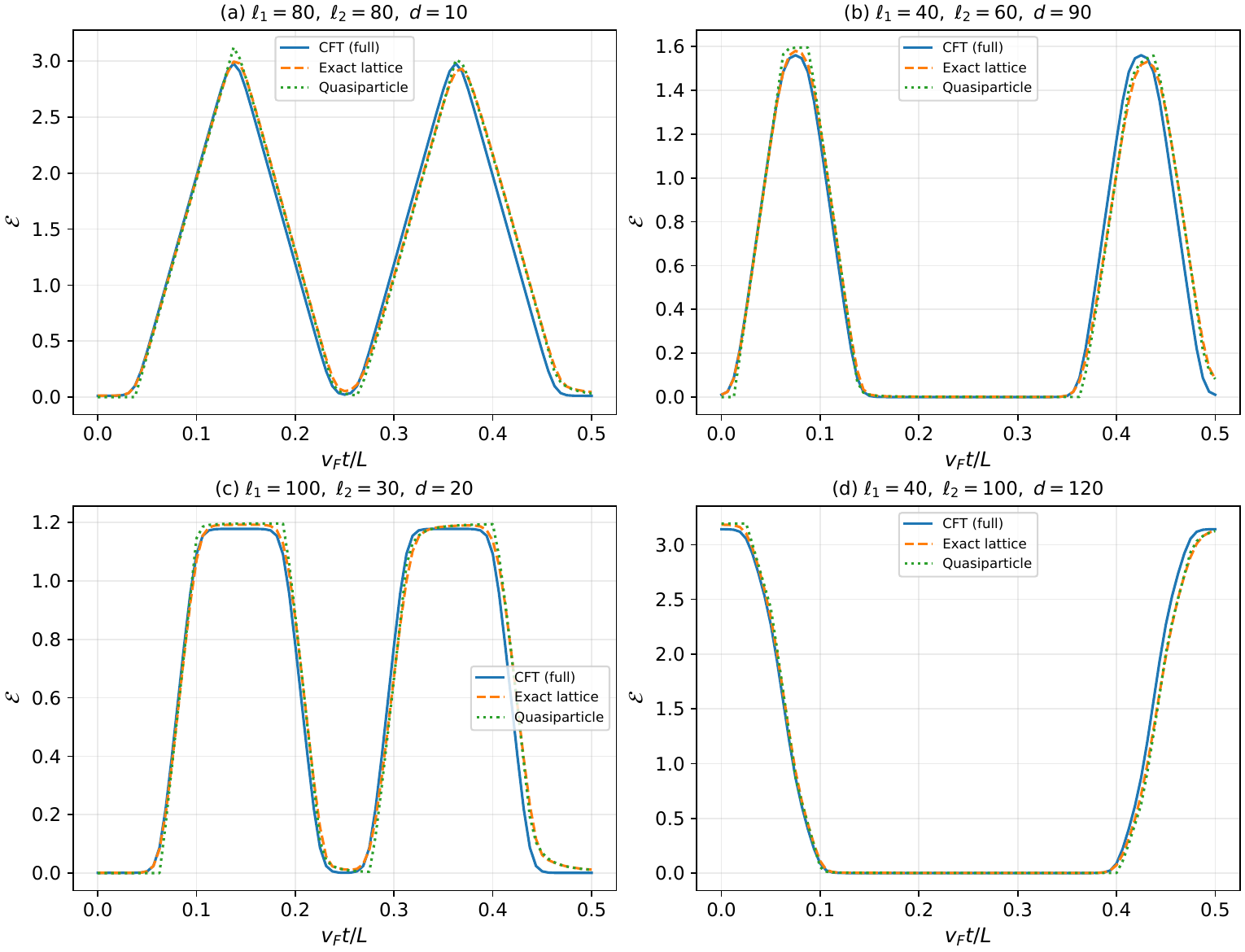}
  \caption{Fermionic logarithmic negativity following a quench from a crosscap thermal pure state with $L=400$, $J=1$ and $\beta=5$ ($\vf\beta/L=0.05$), for four interval geometries $(\ell_1,\ell_2,d)$: (a) $(80,80,10)$, (b) $(40,60,90)$, (c) $(100,30,20)$ and (d) $(40,100,120)$. Solid, dashed and dotted curves are the full CFT expression \eqref{eq:finiteNegativity}, the exact Gaussian lattice result \eqref{eq:Elatspectrum} and the full-dispersion quasiparticle prediction \eqref{eq:QPneg}, respectively.}
  \label{fig:smallbetaNumerics}
\end{figure}

\subsection{Partial time reversal and the composite Gaussian operator}

Ordering the Majorana operators in $A$ so that the $2\ell_1$ operators of $A_1$ come before the $2\ell_2$ operators of $A_2$, we partition $\Gamma_A$ into blocks:
\begin{equation}
  \Gamma_A=\begin{pmatrix}\Gamma_{11}&\Gamma_{12}\\\Gamma_{21}&\Gamma_{22}\end{pmatrix}.
  \label{eq:Gammablocks}
\end{equation}
According to the Majorana phase rule \eqref{eq:PTRdefinition}, $\rho_A^{\PTR}$ and $(\rho_A^{\PTR})^\dagger$ are Gaussian operators characterized by the complex covariance matrices
\begin{equation}
  \Gamma_\pm=\begin{pmatrix}
  \Gamma_{11}&\pm\ii\Gamma_{12}\\
  \pm\ii\Gamma_{21}&-\Gamma_{22}
  \end{pmatrix}.
  \label{eq:Gammapm}
\end{equation}
Although neither $\rho_A^{\PTR}$ nor $(\rho_A^{\PTR})^\dagger$ is Hermitian in general, their normalized product defines the positive semidefinite Gaussian density matrix $\rho_\times$ in \eqref{eq:rhoCross}.

We introduce the matrices $G=\ii\Gamma_A$, $G_\pm=\ii\Gamma_\pm$, and $G_\times=\ii\Gamma_\times$, where $\Gamma_\times$ is the covariance matrix of $\rho_\times$. Using the composition rule for fermionic Gaussian operators \cite{FagottiCalabrese}, we obtain
\begin{equation}
  G_\times=\id-(\id-G_-)(\id+G_+G_-)^{-1}(\id-G_+),
  \label{eq:Gcross}
\end{equation}
where $\id$ is the $2\ell_A\times 2\ell_A$ identity matrix. Since $G_-=G_+^\dagger$, the matrix $\id+G_+G_-$ is positive definite and hence invertible. The Hermitian matrix $G_\times$ has eigenvalues $\pm\nu_j^\times$ with $0\leq\nu_j^\times\leq1$.

Since the entropy is invariant under $\nu_j\to-\nu_j$, we may take the nonnegative representative of each canonical eigenvalue pair in the entropy formulas. For a normalized fermionic Gaussian state $\rho$, the R\'enyi entropy is then given by
\begin{equation}
  S_\alpha(\rho)=\frac1{1-\alpha}\sum_j\log\left[
  \left(\frac{1+\nu_j}{2}\right)^\alpha+
  \left(\frac{1-\nu_j}{2}\right)^\alpha\right].
  \label{eq:GaussianRenyi}
\end{equation}
Substituting the canonical spectra $\{\nu_j\}$ of $\rho_A$ and $\{\nu_j^\times\}$ of $\rho_\times$ into \eqref{eq:RenyiRatioEntropy} and \eqref{eq:negEntropy} yields the exact finite-lattice replica ratios and logarithmic negativity. At $n_e=2$, $\cR_2=1$ holds identically. Most importantly, the logarithmic negativity is evaluated directly without any analytic continuation:
\begin{equation}
  \cE^{\mathrm{lat}}(t)=\frac12\sum_{j=1}^{\ell_A}
  \log\left[\frac{1+\nu_j^2}{2}\left(1+\sqrt{1-(\nu_j^\times)^2}\right)\right].
  \label{eq:Elatspectrum}
\end{equation}
Using the Fourier expressions in Appendix~\ref{app:correlators} to construct $\Gamma_A(t)$ at any $\beta$ and $t$, equations \eqref{eq:Gcross}--\eqref{eq:Elatspectrum} require only matrix operations of dimension $2\ell_A$ and scale cubically with subsystem size.

\subsection{Comparison with the CFT and quasiparticle predictions}
\label{sec:numericalcomparison}
\begin{figure}[H]
  \centering
  \includegraphics[width=16cm]{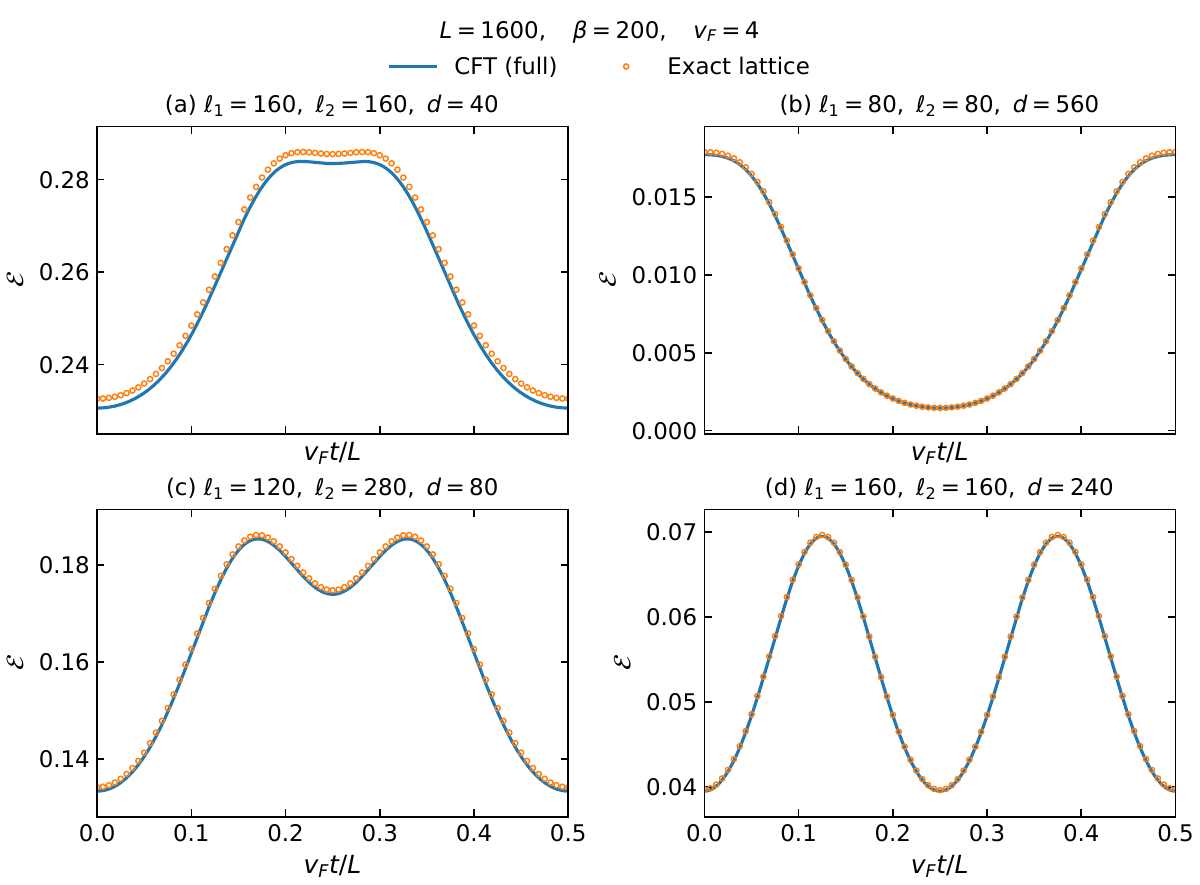}
  \caption{Fermionic logarithmic negativity at larger $\beta$, $L=1600$, $J=1$ and $\beta=200$ ($\vf\beta/L=0.5$). The interval geometries $(\ell_1,\ell_2,d)$ are (a) $(160,160,40)$, (b) $(80,80,560)$, (c) $(120,280,80)$ and (d) $(160,160,240)$. Solid curves are the full CFT expression \eqref{eq:finiteNegativity}. Open circles are exact lattice values. }
  \label{fig:largebetaNumerics}
\end{figure}
We now compare the exact lattice result \eqref{eq:Elatspectrum} with the CFT result \eqref{eq:finiteNegativity} and the quasiparticle prediction \eqref{eq:QPneg}. We set $a=J=1$, so that the Fermi velocity is $\vf=4$. To compare with the CFT results, we restore the Fermi velocity by setting $\tau=\ii\vf\beta/L$ and $s=2\vf t/L$. The lattice covariance matrix is constructed using the Fourier representation given in Appendix~\ref{app:correlators}.

Figure~\ref{fig:smallbetaNumerics} shows the time evolution of the fermionic negativity for $\vf\beta/L=0.05$ and four different interval configurations. Both the CFT and quasiparticle predictions are in good agreement with the exact lattice results. The quasiparticle formula accounts for the broadening and delay of the returning peaks due to the nonlinear lattice dispersion, whereas the CFT formula captures the smoothing of the negativity near the switching times due to the finite value of $\beta$.

In Fig.~\ref{fig:largebetaNumerics}, we consider a larger value of $\vf\beta/L=0.5$, for which the quasiparticle approximation is no longer applicable. The negativity exhibits smooth oscillations rather than the piecewise-linear behavior characteristic of the small-$\beta$ limit. The CFT results remain in good agreement with the exact lattice data for all four interval configurations.

At fixed $\vf\beta/L$ and fixed ratios $\ell_1/L$, $\ell_2/L$, and $d/L$, the agreement between the lattice and CFT results improves as the system size increases.

\section{Discussion and outlook}
\label{sec:discussion}

In this paper, we have analyzed the time evolution of fermionic entanglement negativity between two disjoint intervals after a quench from a crosscap thermal pure state in a $(1+1)$-dimensional free Dirac theory. Using the replica approach for fermionic partial time reversal and mapping the problem to vertex-operator correlation functions on the Klein bottle, we derived closed-form expressions for the logarithmic negativity and its normalized even replica moments at arbitrary finite $\beta/L$. We also showed that the CFT negativity equals half of the R\'enyi mutual information of order $1/2$ for arbitrary finite $\beta/L$.

Two distinct physical regimes emerge from the exact theta-function solution. When the interval lengths and both separations between them are much larger than $\beta$, the leading negativity is proportional to the circular overlap length $\ell_{12}(t)$ in \eqref{eq:overlapgeometry}. This scaling behavior admits a direct interpretation in terms of ballistically propagating antipodal quasiparticle pairs, and taking the continuum limit of our full-dispersion lattice quasiparticle formula reproduces the exact CFT coefficient. In the opposite regime $\beta\gg L$, Euclidean state preparation projects the initial state close to the conformal vacuum. The negativity approaches its ground-state value on the circle with a weak, geometry-dependent oscillatory correction generically of order $\e^{-\pi\beta/L}$. 

Using Gaussian covariance-matrix techniques, we also formulated an exact lattice method that evaluates the fermionic negativity and its even replica moments directly without analytic continuation. Numerical comparisons across four interval geometries at small and intermediate $\beta/L$ show close agreement with the finite-circumference CFT formula. At small $\beta$, the full-dispersion quasiparticle model also accounts for lattice band-curvature effects, whereas at larger $\beta$ the agreement with CFT persists well beyond the regime where localized pair counting holds. Future directions include extending these results to interacting integrable models and exploring symmetry-resolved negativity in quench protocols initialized from long-range entangled states \cite{CornfeldGoldsteinSela,MurcianoSymmetryNegativity,ParezBonsignoriCalabrese}.

\section{Acknowledgments}
H.-H.C. acknowledges support from the National Natural Science Foundation of China (Grant No. 12465014).

\appendix

\section{Properties of Jacobi theta functions and the Dedekind eta function}
\label{app:theta}

Setting $q = \e^{\ii\pi\tau}$ with $\operatorname{Im}\tau > 0$, we follow the standard period-one conventions for the four Jacobi theta functions and the Dedekind eta function \cite{DiFrancesco,Polchinski}:
\begin{align}
  \theta_1(z\mid\tau)
  &= 2\sum_{m=0}^{\infty} (-1)^m q^{(m+1/2)^2}\sin\bigl[(2m+1)\pi z\bigr],
  \label{eq:theta1def}\\
  \theta_2(z\mid\tau)
  &= 2\sum_{m=0}^{\infty} q^{(m+1/2)^2}\cos\bigl[(2m+1)\pi z\bigr],
  \label{eq:theta2def}\\
  \theta_3(z\mid\tau)
  &= \sum_{m\in\mathbb{Z}} q^{m^2}\e^{2\pi\ii mz}
   = 1 + 2\sum_{m=1}^{\infty} q^{m^2}\cos(2\pi mz),
  \label{eq:theta3def}\\
  \theta_4(z\mid\tau)
  &= \sum_{m\in\mathbb{Z}} (-1)^m q^{m^2}\e^{2\pi\ii mz}
   = 1 + 2\sum_{m=1}^{\infty} (-1)^m q^{m^2}\cos(2\pi mz),
  \label{eq:theta4def}\\
  \eta(\tau)
  &= q^{1/12}\prod_{m=1}^{\infty}(1 - q^{2m}).
  \label{eq:etadef}
\end{align}

Using the Jacobi triple product identity, the theta functions can also be expressed as infinite products:
\begin{align}
  \theta_1(z\mid\tau)
  &=2q^{1/4}\sin(\pi z)\prod_{m=1}^{\infty}(1-q^{2m})(1-2q^{2m}\cos(2\pi z)+q^{4m}),
  \label{eq:theta1product}\\
  \theta_2(z\mid\tau)
  &=2q^{1/4}\cos(\pi z)\prod_{m=1}^{\infty}(1-q^{2m})(1+2q^{2m}\cos(2\pi z)+q^{4m}),
  \label{eq:theta2product}\\
  \theta_3(z\mid\tau)
  &=\prod_{m=1}^{\infty}(1-q^{2m})(1+2q^{2m-1}\cos(2\pi z)+q^{4m-2}),
  \label{eq:theta3product}\\
  \theta_4(z\mid\tau)
  &=\prod_{m=1}^{\infty}(1-q^{2m})(1-2q^{2m-1}\cos(2\pi z)+q^{4m-2}).
  \label{eq:theta4product}
\end{align}
It follows from these expressions that $\theta_1$ is odd, while the other three theta functions are even:
\begin{equation}
  \theta_1(-z\mid\tau)=-\theta_1(z\mid\tau),\qquad
  \theta_j(-z\mid\tau)=\theta_j(z\mid\tau),\quad j=2,3,4.
  \label{eq:thetaParity}
\end{equation}
The theta functions satisfy the following periodicity and quasi-periodicity relations:
\begin{align}
  \theta_1(z+1\mid\tau)&=-\theta_1(z\mid\tau),&
  \theta_1(z+\tau\mid\tau)&=-\e^{-\ii\pi\tau-2\pi\ii z}\theta_1(z\mid\tau),\\
  \theta_2(z+1\mid\tau)&=-\theta_2(z\mid\tau),&
  \theta_2(z+\tau\mid\tau)&=\e^{-\ii\pi\tau-2\pi\ii z}\theta_2(z\mid\tau),\\
  \theta_3(z+1\mid\tau)&=\theta_3(z\mid\tau),&
  \theta_3(z+\tau\mid\tau)&=\e^{-\ii\pi\tau-2\pi\ii z}\theta_3(z\mid\tau),\\
  \theta_4(z+1\mid\tau)&=\theta_4(z\mid\tau),&
  \theta_4(z+\tau\mid\tau)&=-\e^{-\ii\pi\tau-2\pi\ii z}\theta_4(z\mid\tau).
  \label{eq:thetaPeriodicity}
\end{align}
Shifts by half a period relate different theta functions. In particular,
\begin{align}
  \theta_1\left(z+\frac12\,\middle|\,\tau\right)&=\theta_2(z\mid\tau),\\
  \theta_2\left(z+\frac12\,\middle|\,\tau\right)&=-\theta_1(z\mid\tau),\\
  \theta_3\left(z+\frac12\,\middle|\,\tau\right)&=\theta_4(z\mid\tau),\\
  \theta_4\left(z+\frac12\,\middle|\,\tau\right)&=\theta_3(z\mid\tau).
  \label{eq:thetaHalfSpatial}
\end{align}
Another useful identity is
\begin{equation}
  \theta_2\left(z\pm\frac{\tau}{2}\,\middle|\,\tau\right)
  =\e^{-\ii\pi\tau/4\mp\ii\pi z}\theta_3(z\mid\tau),
  \label{eq:thetaHalfTemporal}
\end{equation}
which is used in the calculation of the Klein-bottle correlation functions.

For purely imaginary $\tau=\ii\lambda$ with $\lambda>0$ and real $z$, all four theta functions are real-valued. In particular, the infinite product representation of $\theta_3$ can be written as
\begin{equation}
  \theta_3(z\mid\ii\lambda)=\prod_{m=1}^{\infty}(1-q^{2m})\left|1+q^{2m-1}\e^{2\pi\ii z}\right|^2>0,
\end{equation}
where $q=\e^{-\pi\lambda}\in(0,1)$. Similarly, $\theta_4(z\mid\ii\lambda)>0$. From \eqref{eq:theta1product}, we also find that $\theta_1(z\mid\ii\lambda)>0$ for $0<z<1$ and vanishes at integer values of $z$.

Differentiating \eqref{eq:theta1product} with respect to $z$ at $z=0$, we obtain
\begin{equation}
  \theta_1'(0\mid\tau)=2\pi q^{1/4}\prod_{m=1}^{\infty}(1-q^{2m})^3=2\pi\eta(\tau)^3.
  \label{eq:thetaDerivative}
\end{equation}

Under the modular $S$-transformation $\tau \mapsto -1/\tau$, these theta functions transform according to
\begin{align}
  \theta_1(z\mid\tau) &= \ii(-\ii\tau)^{-1/2}\e^{-\ii\pi z^2/\tau}\,\theta_1\!\left(\frac{z}{\tau}\,\middle|\,-\frac{1}{\tau}\right),
  \\
  \theta_2(z\mid\tau) &= (-\ii\tau)^{-1/2}\e^{-\ii\pi z^2/\tau}\,\theta_4\!\left(\frac{z}{\tau}\,\middle|\,-\frac{1}{\tau}\right),
  \\
  \theta_3(z\mid\tau) &= (-\ii\tau)^{-1/2}\e^{-\ii\pi z^2/\tau}\,\theta_3\!\left(\frac{z}{\tau}\,\middle|\,-\frac{1}{\tau}\right),
  \\
  \theta_4(z\mid\tau) &= (-\ii\tau)^{-1/2}\e^{-\ii\pi z^2/\tau}\,\theta_2\!\left(\frac{z}{\tau}\,\middle|\,-\frac{1}{\tau}\right).
\end{align}
The Dedekind eta function transforms as
\begin{equation}
  \eta(-1/\tau)=(-\ii\tau)^{1/2}\eta(\tau).
\end{equation}
Setting $\tau = \ii\lambda$ directly yields the Poisson-resummed expansions \eqref{eq:poisson3} and \eqref{eq:poisson1} used in the small-$\beta$ analysis.
\section{Derivation of the overlap length}
\label{app:overlap}

In this appendix, we derive the explicit expression for the overlap length $\ell_{12}(t)$ in \eqref{eq:overlapminmax} and establish its geometric interpretation in \eqref{eq:overlapgeometry}.

Substituting the asymptotic kernel \eqref{eq:Xiasymptotic} into the Klein-bottle cross ratio \eqref{eq:klein_cross_ratio}, we obtain \eqref{eq:chiasymptotic}, with
\begin{align}
  \ell_{12}(t)&=L\biggl[
  \min\left\{x_{31},1-x_{31},\frac{D(t)}{L}\right\}
  +\min\left\{x_{42},1-x_{42},\frac{D(t)}{L}\right\}
  \notag\\
  &\qquad-\min\left\{x_{41},1-x_{41},\frac{D(t)}{L}\right\}
  -\min\left\{x_{32},1-x_{32},\frac{D(t)}{L}\right\}\biggr].
  \label{eq:overlappositive}
\end{align}
For brevity, we suppress the time dependence of $D(t)$ and $\ell_{12}(t)$ in the following derivation and define
\begin{equation}
  f_D(x)=\min\{x,L-x,D\}.
  \label{eq:overlapkernel}
\end{equation}
Expressing the endpoint separations in terms of $\ell_1$, $\ell_2$, and $d$, we can rewrite \eqref{eq:overlappositive} as
\begin{equation}
  \ell_{12}=f_D(d+\ell_1)+f_D(d+\ell_2)-f_D(d+\ell_1+\ell_2)-f_D(d).
  \label{eq:overlapendpoints}
\end{equation}
Since $0\leq D\leq L/2$, at least one of $x$ and $L-x$ is greater than or equal to $D$. Hence, at least one of $\min\{x,D\}$ and $\min\{L-x,D\}$ is equal to $D$. Using $\min\{a,b\}=a+b-\max\{a,b\}$, we obtain
\begin{align}
  f_D(x)&=\min\{x,D\}+\min\{L-x,D\}-D
  \notag\\
  &=\min\{x,D\}+\min\{x,L-D\}-x,
  \label{eq:minidentity}
\end{align}
where the second equality follows from $\min\{L-x,D\}-D=\min\{L-D-x,0\}=\min\{L-D,x\}-x$.

Substituting \eqref{eq:minidentity} into \eqref{eq:overlapendpoints}, the terms linear in the endpoint separations cancel, and we obtain
\begin{equation}
  \ell_{12}=F(D)+F(L-D),
  \label{eq:overlapdecomposition}
\end{equation}
where
\begin{align}
  F(u)&=\min\{d+\ell_1,u\}+\min\{d+\ell_2,u\}
  \notag\\
  &\quad-\min\{d+\ell_1+\ell_2,u\}-\min\{d,u\}.
  \label{eq:overlapfunction}
\end{align}
Using the identity $\min\{a,u\}=u-\max\{0,u-a\}$, we can further simplify \eqref{eq:overlapfunction} as
\begin{equation}
  F(u)=(v)_+-(v-\ell_1)_+-(v-\ell_2)_++(v-\ell_1-\ell_2)_+,
  \label{eq:overlappositivepart}
\end{equation}
where $v=u-d$ and $(x)_+\equiv\max\{0,x\}$.

To understand the geometric meaning of $F(u)$, we consider the two intervals in \eqref{eq:placedintervals} on the real line. After shifting $A_2$ to the left by a distance $u$, the two intervals are given by
\begin{align}
  A_1&=[0,\ell_1],\notag\\
  A_2-u&=[\ell_1+d-u,\ell_1+d+\ell_2-u]
  =[\ell_1-v,\ell_1+\ell_2-v].
  \label{eq:shiftedintervals}
\end{align}
Let $\mathcal L_{A_1}(y)$ denote the length of the portion of $A_1$ to the right of a point $y$. We have
\begin{equation}
  \mathcal L_{A_1}(y)=(\ell_1-y)_+-(-y)_+,
  \label{eq:truncatedlength}
\end{equation}
where the second term subtracts the part lying to the left of the origin when $y<0$. The overlap length between $A_1$ and $A_2-u$ is therefore
\begin{align}
  \abs{A_1\cap(A_2-u)}
  &=\mathcal L_{A_1}(\ell_1-v)-\mathcal L_{A_1}(\ell_1+\ell_2-v)
  \notag\\
  &=(v)_+-(v-\ell_1)_+-(v-\ell_2)_++(v-\ell_1-\ell_2)_+
  \notag\\
  &=F(u),
  \label{eq:Fgeometry}
\end{align}
where the last equality follows from \eqref{eq:overlappositivepart}. This establishes the geometric interpretation of $F(u)$ as the overlap length between $A_1$ and $A_2-u$.

For two intervals $[a_1,a_2]$ and $[b_1,b_2]$, the left and right endpoints of their intersection are given by $\max\{a_1,b_1\}$ and $\min\{a_2,b_2\}$, respectively, provided that the intervals overlap. Their overlap length can thus be written as
\begin{equation}
  \abs{[a_1,a_2]\cap[b_1,b_2]}=\max\{0,\min\{a_2,b_2\}-\max\{a_1,b_1\}\}.
  \label{eq:generalintervaloverlap}
\end{equation}
Using the identity
\begin{align}
  \min\{a_2,b_2\}-\max\{a_1,b_1\}
  &=\min\{a_2,b_2\}+\min\{-a_1,-b_1\}
  \notag\\
  &=\min\{a_2-a_1,a_2-b_1,b_2-a_1,b_2-b_1\},
  \label{eq:minmaxidentity}
\end{align}
and applying \eqref{eq:generalintervaloverlap} to the intervals in \eqref{eq:shiftedintervals}, we obtain
\begin{align}
  F(u)&=\max\bigl\{0,\min\{\ell_1,\ell_1+d+\ell_2-u\}-\max\{0,\ell_1+d-u\}\bigr\}
  \notag\\
  &=\max\bigl\{0,\min\{\ell_1,\ell_2,u-d,d+\ell_1+\ell_2-u\}\bigr\}.
  \label{eq:overlaplength}
\end{align}
Substituting \eqref{eq:overlaplength} into \eqref{eq:overlapdecomposition}, we recover \eqref{eq:overlapminmax}.

For $0\leq u\leq L$, any portion of $A_2-u$ lying at negative coordinates is mapped to the right of $A_1$ upon adding $L$ and therefore does not contribute to the overlap. Thus, $F(u)$ also gives the overlap length between $A_1$ and $A_2-u$ on the circle. Since a shift by $-(L-D)$ is equivalent to a shift by $D$ modulo $L$, \eqref{eq:overlapdecomposition} becomes
\begin{align}
  \ell_{12}(t)&=F(D(t))+F(L-D(t))
  \notag\\
  &=\abs{A_1\cap(A_2-D(t))}+\abs{A_1\cap(A_2+D(t))},
  \label{eq:overlapgeometryderivation}
\end{align}
which completes the derivation of \eqref{eq:overlapgeometry}.

\section{Fourier representation of the lattice covariance matrix}
\label{app:correlators}

The momentum-space BCS factorization \eqref{eq:exactBCS} yields a closed-form expression for the time-evolved covariance matrix $\Gamma(t)$ without requiring numerical matrix exponentiation. Summing over all antiperiodic lattice momenta $k = \frac{\pi}{N}(m + 1/2)$ with $m = -N, \ldots, N-1$, the normal and anomalous two-point correlation matrices are
\begin{align}
  C_{ij}(t) &\equiv \bra{\Psi_\beta(t)} c_i^\dagger c_j \ket{\Psi_\beta(t)}
  = \frac{1}{2N}\sum_k \e^{\ii k(j-i)}\, n_k,
  \label{eq:Cij}\\
  F_{ij}(t) &\equiv \bra{\Psi_\beta(t)} c_i c_j \ket{\Psi_\beta(t)}
  = -\frac{1}{2N}\sum_k \frac{\exp\!\bigl[\ii k(i - j + N) - 2\ii \epsilon_k t\bigr]}{2\cosh(\beta \epsilon_k/2)}.
  \label{eq:Fij}
\end{align}
Here $C_{ij}$ is independent of time because the mode occupations $n_k$ are conserved, while all real-time evolution enters through the phase factor $\e^{-2\ii \epsilon_k t}$ in the anomalous correlator $F_{ij}(t)$. Setting $\beta=0$ and $t=0$ in \eqref{eq:Cij} and \eqref{eq:Fij} recovers the bare crosscap correlation matrices \eqref{eq:crosscapcorrelators}.

Ordering the Majorana operators as $(\gamma_1, \gamma_3, \ldots, \gamma_{4N-1}, \gamma_2, \gamma_4, \ldots, \gamma_{4N})^{\mathsf{T}}$, the $4N \times 4N$ covariance matrix takes the $2\times 2$ block form
\begin{equation}
  \Gamma(t) =
  \begin{pmatrix}
    -2\operatorname{Im}[C(t) + F(t)] & 2\operatorname{Re}[C(t) + F(t)] - \id_{2N} \\
    \id_{2N} - 2\operatorname{Re}[C(t) - F(t)] & 2\operatorname{Im}[F(t) - C(t)]
  \end{pmatrix}.
  \label{eq:GammaCF}
\end{equation}
Conjugating \eqref{eq:GammaCF} by the permutation matrix that maps $(1,3,\ldots,4N-1,2,4,\ldots,4N)$ to $(1,2,\ldots,4N)$ reproduces the site-ordered covariance matrix \eqref{eq:Gammatime} obtained from the Riccati evolution.


\begin{thebibliography}{99}

\bibitem{AmicoReview}
L.~Amico, R.~Fazio, A.~Osterloh and V.~Vedral,
\emph{Entanglement in many-body systems},
\href{https://doi.org/10.1103/RevModPhys.80.517}{Rev. Mod. Phys. \textbf{80} (2008) 517}
[\href{https://arxiv.org/abs/quant-ph/0703044}{quant-ph/0703044}].

\bibitem{EisertAreaLaw}
J.~Eisert, M.~Cramer and M.B.~Plenio,
\emph{Colloquium: Area laws for the entanglement entropy},
\href{https://doi.org/10.1103/RevModPhys.82.277}{Rev. Mod. Phys. \textbf{82} (2010) 277}
[\href{https://arxiv.org/abs/0808.3773}{arXiv:0808.3773}].

\bibitem{CalabreseCardy2004}
P.~Calabrese and J.~Cardy,
\emph{Entanglement entropy and quantum field theory},
\href{https://doi.org/10.1088/1742-5468/2004/06/P06002}{J. Stat. Mech. (2004) P06002}
[\href{https://arxiv.org/abs/hep-th/0405152}{hep-th/0405152}].

\bibitem{CalabreseCardyReview}
P.~Calabrese and J.~Cardy,
\emph{Entanglement entropy and conformal field theory},
\href{https://doi.org/10.1088/1751-8113/42/50/504005}{J. Phys. A \textbf{42} (2009) 504005}
[\href{https://arxiv.org/abs/0905.4013}{arXiv:0905.4013}].

\bibitem{CalabreseCardy}
P.~Calabrese and J.~Cardy,
\emph{Evolution of entanglement entropy in one-dimensional systems},
\href{https://doi.org/10.1088/1742-5468/2005/04/P04010}{J. Stat. Mech. (2005) P04010}
[\href{https://arxiv.org/abs/cond-mat/0503393}{cond-mat/0503393}].

\bibitem{CalabreseCardy2006}
P.~Calabrese and J.~Cardy,
\emph{Time dependence of correlation functions following a quantum quench},
\href{https://doi.org/10.1103/PhysRevLett.96.136801}{Phys. Rev. Lett. \textbf{96} (2006) 136801}
[\href{https://arxiv.org/abs/cond-mat/0601225}{cond-mat/0601225}].

\bibitem{CalabreseCardy2007}
P.~Calabrese and J.~Cardy,
\emph{Quantum quenches in extended systems},
\href{https://doi.org/10.1088/1742-5468/2007/06/P06008}{J. Stat. Mech. (2007) P06008}
[\href{https://arxiv.org/abs/0704.1880}{arXiv:0704.1880}].

\bibitem{AlbaCalabresePNAS}
V.~Alba and P.~Calabrese,
\emph{Entanglement and thermodynamics after a quantum quench in integrable systems},
\href{https://doi.org/10.1073/pnas.1703516114}{Proc. Natl. Acad. Sci. U.S.A. \textbf{114} (2017) 7947}
[\href{https://arxiv.org/abs/1608.00614}{arXiv:1608.00614}].

\bibitem{AlbaCalabreseSciPost}
V.~Alba and P.~Calabrese,
\emph{Entanglement dynamics after quantum quenches in generic integrable systems},
\href{https://doi.org/10.21468/SciPostPhys.4.3.017}{SciPost Phys. \textbf{4} (2018) 017}
[\href{https://arxiv.org/abs/1712.07529}{arXiv:1712.07529}].

\bibitem{CalabreseLectures}
P.~Calabrese,
\emph{Entanglement spreading in non-equilibrium integrable systems},
\href{https://doi.org/10.21468/SciPostPhysLectNotes.20}{SciPost Phys. Lect. Notes \textbf{20} (2020)}
[\href{https://arxiv.org/abs/2008.11080}{arXiv:2008.11080}].

\bibitem{WeiYoneta}
Z.~Wei and Y.~Yoneta,
\emph{Crosscap quenches and entanglement evolution},
\href{https://doi.org/10.1007/JHEP05(2026)230}{JHEP \textbf{05} (2026) 230}
[\href{https://arxiv.org/abs/2412.18610}{arXiv:2412.18610}].

\bibitem{ChalasCrosscap}
K.~Chalas, P.~Calabrese and C.~Rylands,
\emph{Quench dynamics of entanglement from crosscap states},
\href{https://doi.org/10.21468/SciPostPhys.19.5.132}{SciPost Phys. \textbf{19} (2025) 132}
[\href{https://arxiv.org/abs/2412.04187}{arXiv:2412.04187}].

\bibitem{ChalasMultipodal}
K.~Chalas, P.~Calabrese and C.~Rylands,
\emph{Entanglement evolution from entangled multipodal states},
\href{https://arxiv.org/abs/2512.03032}{arXiv:2512.03032}.

\bibitem{SabadiniAlba}
E.~Sabadini and V.~Alba,
\emph{Going beyond the standard quasiparticle picture: Entanglement spreading after quenching from highly entangled states},
\href{https://arxiv.org/abs/2611.15409}{arXiv:2611.15409}.

\bibitem{ChalasAsymmetry}
K.~Chalas, P.~Calabrese and C.~Rylands,
\emph{From nonlocal correlations to local symmetry breaking: Asymmetry dynamics of crosscap states},
\href{https://arxiv.org/abs/2611.23224}{arXiv:2611.23224}.

\bibitem{ChenScramblingMpemba}
H.-H.~Chen,
\emph{Scrambling Mpemba Effect},
\href{https://arxiv.org/abs/2611.37135}{arXiv:2611.37135}.

\bibitem{Chalas2026}
K.~Chalas, P.~Calabrese and S.~Sotiriadis,
\emph{Entanglement evolution from bosonic crosscap states},
\href{https://arxiv.org/abs/2612.11975}{arXiv:2612.11975}.

\bibitem{Peres}
A.~Peres,
\emph{Separability criterion for density matrices},
\href{https://doi.org/10.1103/PhysRevLett.77.1413}{Phys. Rev. Lett. \textbf{77} (1996) 1413}
[\href{https://arxiv.org/abs/quant-ph/9604005}{quant-ph/9604005}].

\bibitem{Horodecki}
M.~Horodecki, P.~Horodecki and R.~Horodecki,
\emph{Separability of mixed states: necessary and sufficient conditions},
\href{https://doi.org/10.1016/S0375-9601(96)00706-2}{Phys. Lett. A \textbf{223} (1996) 1}
[\href{https://arxiv.org/abs/quant-ph/9605038}{quant-ph/9605038}].

\bibitem{VidalWerner}
G.~Vidal and R.F.~Werner,
\emph{Computable measure of entanglement},
\href{https://doi.org/10.1103/PhysRevA.65.032314}{Phys. Rev. A \textbf{65} (2002) 032314}
[\href{https://arxiv.org/abs/quant-ph/0102117}{quant-ph/0102117}].

\bibitem{Plenio}
M.B.~Plenio,
\emph{Logarithmic negativity: a full entanglement monotone that is not convex},
\href{https://doi.org/10.1103/PhysRevLett.95.090503}{Phys. Rev. Lett. \textbf{95} (2005) 090503}
[\href{https://arxiv.org/abs/quant-ph/0505071}{quant-ph/0505071}].

\bibitem{CCT2012}
P.~Calabrese, J.~Cardy and E.~Tonni,
\emph{Entanglement negativity in quantum field theory},
\href{https://doi.org/10.1103/PhysRevLett.109.130502}{Phys. Rev. Lett. \textbf{109} (2012) 130502}
[\href{https://arxiv.org/abs/1206.3092}{arXiv:1206.3092}].

\bibitem{CCT2013}
P.~Calabrese, J.~Cardy and E.~Tonni,
\emph{Entanglement negativity in extended systems: a field theoretical approach},
\href{https://doi.org/10.1088/1742-5468/2013/02/P02008}{J. Stat. Mech. (2013) P02008}
[\href{https://arxiv.org/abs/1210.5359}{arXiv:1210.5359}].

\bibitem{CardyCastroDoyon}
J.L.~Cardy, O.A.~Castro-Alvaredo and B.~Doyon,
\emph{Form factors of branch-point twist fields in quantum integrable models and entanglement entropy},
\href{https://doi.org/10.1007/s10955-007-9422-x}{J. Stat. Phys. \textbf{130} (2008) 129}
[\href{https://arxiv.org/abs/0706.3384}{arXiv:0706.3384}].

\bibitem{Shapourian}
H.~Shapourian, K.~Shiozaki and S.~Ryu,
\emph{Partial time-reversal transformation and entanglement negativity in fermionic systems},
\href{https://doi.org/10.1103/PhysRevB.95.165101}{Phys. Rev. B \textbf{95} (2017) 165101}
[\href{https://arxiv.org/abs/1611.07536}{arXiv:1611.07536}].

\bibitem{ShapourianRyuFinite}
H.~Shapourian and S.~Ryu,
\emph{Finite-temperature entanglement negativity of free fermions},
\href{https://doi.org/10.1088/1742-5468/ab11e0}{J. Stat. Mech. (2019) 043106}
[\href{https://arxiv.org/abs/1807.09808}{arXiv:1807.09808}].

\bibitem{MurcianoSymmetryNegativity}
S.~Murciano, R.~Bonsignori and P.~Calabrese,
\emph{Symmetry decomposition of negativity of massless free fermions},
\href{https://doi.org/10.21468/SciPostPhys.10.5.111}{SciPost Phys. \textbf{10} (2021) 111}
[\href{https://arxiv.org/abs/2102.10054}{arXiv:2102.10054}].

\bibitem{CoserQuench}
A.~Coser, E.~Tonni and P.~Calabrese,
\emph{Entanglement negativity after a global quantum quench},
\href{https://doi.org/10.1088/1742-5468/2014/12/P12017}{J. Stat. Mech. (2014) P12017}
[\href{https://arxiv.org/abs/1410.0900}{arXiv:1410.0900}].

\bibitem{AlbaCalabreseNegativity}
V.~Alba and P.~Calabrese,
\emph{Quantum information dynamics in multipartite integrable systems},
\href{https://doi.org/10.1209/0295-5075/126/60001}{Europhys. Lett. \textbf{126} (2019) 60001}
[\href{https://arxiv.org/abs/1809.09119}{arXiv:1809.09119}].

\bibitem{MurcianoAlbaCalabrese}
S.~Murciano, V.~Alba and P.~Calabrese,
\emph{Quench dynamics of R\'enyi negativities and the quasiparticle picture},
\href{https://doi.org/10.1007/978-3-031-03998-0_14}{in \emph{Entanglement in Spin Chains}, A.~Bayat, S.~Bose and H.~Johannesson, eds., Springer (2022), pp.~397--424}
[\href{https://arxiv.org/abs/2110.14589}{arXiv:2110.14589}].

\bibitem{ParezBonsignoriCalabrese}
G.~Parez, R.~Bonsignori and P.~Calabrese,
\emph{Dynamics of charge-imbalance-resolved entanglement negativity after a quench in a free-fermion model},
\href{https://doi.org/10.1088/1742-5468/ac666c}{J. Stat. Mech. (2022) 053103}
[Erratum ibid. (2023) 089902]
[\href{https://arxiv.org/abs/2202.05309}{arXiv:2202.05309}].

\bibitem{ChenNegativityQuench}
H.-H.~Chen,
\emph{Dynamics of charge imbalance resolved negativity after a global quench in free scalar field theory},
\href{https://doi.org/10.1007/JHEP08(2022)146}{JHEP \textbf{08} (2022) 146}
[Erratum ibid. \href{https://doi.org/10.1007/JHEP10(2022)157}{\textbf{10} (2022) 157}]
[\href{https://arxiv.org/abs/2205.09532}{arXiv:2205.09532}].

\bibitem{Ishibashi}
N.~Ishibashi,
\emph{The boundary and crosscap states in conformal field theories},
\href{https://doi.org/10.1142/S0217732389000320}{Mod. Phys. Lett. A \textbf{4} (1989) 251}.

\bibitem{Fioravanti}
D.~Fioravanti, G.~Pradisi and A.~Sagnotti,
\emph{Sewing constraints and non-orientable open strings},
\href{https://doi.org/10.1016/0370-2693(94)90255-0}{Phys. Lett. B \textbf{321} (1994) 349}
[\href{https://arxiv.org/abs/hep-th/9311183}{hep-th/9311183}].

\bibitem{TuKlein}
H.-H.~Tu,
\emph{Universal entropy of conformal critical theories on a Klein bottle},
\href{https://doi.org/10.1103/PhysRevLett.119.261603}{Phys. Rev. Lett. \textbf{119} (2017) 261603}
[\href{https://arxiv.org/abs/1707.05812}{arXiv:1707.05812}].

\bibitem{ZhangKlein}
Y.~Zhang, A.~Hulsch, H.-C.~Zhang, W.~Tang, L.~Wang and H.-H.~Tu,
\emph{Universal scaling of Klein bottle entropy near conformal critical points},
\href{https://doi.org/10.1103/PhysRevLett.130.151602}{Phys. Rev. Lett. \textbf{130} (2023) 151602}
[\href{https://arxiv.org/abs/2211.09745}{arXiv:2211.09745}].

\bibitem{TangKlein}
W.~Tang, L.~Chen, W.~Li, X.C.~Xie, H.-H.~Tu and L.~Wang,
\emph{Universal boundary entropies in conformal field theory: a quantum Monte Carlo study},
\href{https://doi.org/10.1103/PhysRevB.96.115136}{Phys. Rev. B \textbf{96} (2017) 115136}
[\href{https://arxiv.org/abs/1708.04022}{arXiv:1708.04022}].

\bibitem{CaetanoKomatsu}
J.~Caetano and S.~Komatsu,
\emph{Crosscap states in integrable field theories and spin chains},
\href{https://doi.org/10.1007/s10955-022-02914-6}{J. Stat. Phys. \textbf{187} (2022) 30}
[\href{https://arxiv.org/abs/2111.09901}{arXiv:2111.09901}].

\bibitem{Gombor}
T.~Gombor,
\emph{Integrable crosscap states in $\mathfrak{gl}(N)$ spin chains},
\href{https://doi.org/10.1007/JHEP10(2022)096}{JHEP \textbf{10} (2022) 096}
[\href{https://arxiv.org/abs/2207.10598}{arXiv:2207.10598}].

\bibitem{HeJiang}
M.~He and Y.~Jiang,
\emph{Integrable crosscap states: from spin chains to 1D Bose gas},
\href{https://doi.org/10.1007/JHEP08(2023)079}{JHEP \textbf{08} (2023) 079}
[\href{https://arxiv.org/abs/2305.16046}{arXiv:2305.16046}].

\bibitem{PiroliPozsgayVernier}
L.~Piroli, B.~Pozsgay and E.~Vernier,
\emph{What is an integrable quench?},
\href{https://doi.org/10.1016/j.nuclphysb.2017.10.012}{Nucl. Phys. B \textbf{925} (2017) 362}
[\href{https://arxiv.org/abs/1709.04796}{arXiv:1709.04796}].

\bibitem{SugiuraShimizu}
S.~Sugiura and A.~Shimizu,
\emph{Thermal pure quantum states at finite temperature},
\href{https://doi.org/10.1103/PhysRevLett.108.240401}{Phys. Rev. Lett. \textbf{108} (2012) 240401}
[\href{https://arxiv.org/abs/1112.0740}{arXiv:1112.0740}].

\bibitem{YonetaTPS}
Y.~Yoneta,
\emph{Thermal pure states for systems with antiunitary symmetries and their tensor network representations},
\href{https://doi.org/10.1103/PhysRevResearch.6.L042062}{Phys. Rev. Research \textbf{6} (2024) L042062}
[\href{https://arxiv.org/abs/2407.14454}{arXiv:2407.14454}].

\bibitem{ChenTPQ}
H.-H.~Chen,
\emph{Exact quench dynamics from thermal pure quantum states},
\href{https://doi.org/10.1103/899k-yxpj}{Phys. Rev. B \textbf{114} (2026) L020302}
[\href{https://arxiv.org/abs/2510.05346}{arXiv:2510.05346}].

\bibitem{EislerZimboras}
V.~Eisler and Z.~Zimbor\'as,
\emph{On the partial transpose of fermionic Gaussian states},
\href{https://doi.org/10.1088/1367-2630/17/5/053048}{New J. Phys. \textbf{17} (2015) 053048}
[\href{https://arxiv.org/abs/1502.01369}{arXiv:1502.01369}].

\bibitem{CoserDisjoint}
A.~Coser, E.~Tonni and P.~Calabrese,
\emph{Towards the entanglement negativity of two disjoint intervals for a one dimensional free fermion},
\href{https://doi.org/10.1088/1742-5468/2016/03/033116}{J. Stat. Mech. (2016) 033116}
[\href{https://arxiv.org/abs/1508.00811}{arXiv:1508.00811}].

\bibitem{DiFrancesco}
P.~Di Francesco, P.~Mathieu and D.~S\'en\'echal,
\emph{Conformal Field Theory},
\href{https://doi.org/10.1007/978-1-4612-2256-9}{Springer, New York (1997)}.

\bibitem{Polchinski}
J.~Polchinski,
\emph{String Theory, Vol. 1: An Introduction to the Bosonic String},
\href{https://doi.org/10.1017/CBO9780511816079}{Cambridge University Press (1998)}.

\bibitem{CCTTwoIntervals}
P.~Calabrese, J.~Cardy and E.~Tonni,
\emph{Entanglement entropy of two disjoint intervals in conformal field theory},
\href{https://doi.org/10.1088/1742-5468/2009/11/P11001}{J. Stat. Mech. (2009) P11001}
[\href{https://arxiv.org/abs/0905.2069}{arXiv:0905.2069}].

\bibitem{SpinStructures}
A.~Coser, E.~Tonni and P.~Calabrese,
\emph{Spin structures and entanglement of two disjoint intervals in conformal field theories},
\href{https://doi.org/10.1088/1742-5468/2016/05/053109}{J. Stat. Mech. (2016) 053109}
[\href{https://arxiv.org/abs/1511.08328}{arXiv:1511.08328}].

\bibitem{CasiniHuerta}
H.~Casini and M.~Huerta,
\emph{Entanglement entropy in free quantum field theory},
\href{https://doi.org/10.1088/1751-8113/42/50/504007}{J. Phys. A \textbf{42} (2009) 504007}
[\href{https://arxiv.org/abs/0905.2562}{arXiv:0905.2562}].

\bibitem{ShapourianRuggiero}
H.~Shapourian, P.~Ruggiero, S.~Ryu and P.~Calabrese,
\emph{Twisted and untwisted negativity spectrum of free fermions},
\href{https://doi.org/10.21468/SciPostPhys.7.3.037}{SciPost Phys. \textbf{7} (2019) 037}
[\href{https://arxiv.org/abs/1906.04211}{arXiv:1906.04211}].

\bibitem{Peschel2003}
I.~Peschel,
\emph{Calculation of reduced density matrices from correlation functions},
\href{https://doi.org/10.1088/0305-4470/36/14/101}{J. Phys. A \textbf{36} (2003) L205}
[\href{https://arxiv.org/abs/cond-mat/0212631}{cond-mat/0212631}].

\bibitem{PeschelEisler}
I.~Peschel and V.~Eisler,
\emph{Reduced density matrices and entanglement entropy in free lattice models},
\href{https://doi.org/10.1088/1751-8113/42/50/504003}{J. Phys. A \textbf{42} (2009) 504003}
[\href{https://arxiv.org/abs/0906.1663}{arXiv:0906.1663}].

\bibitem{FagottiCalabrese}
M.~Fagotti and P.~Calabrese,
\emph{Entanglement entropy of two disjoint blocks in XY chains},
\href{https://doi.org/10.1088/1742-5468/2010/04/P04016}{J. Stat. Mech. (2010) P04016}
[\href{https://arxiv.org/abs/1003.1110}{arXiv:1003.1110}].

\bibitem{CornfeldGoldsteinSela}
E.~Cornfeld, M.~Goldstein and E.~Sela,
\emph{Imbalance entanglement: symmetry decomposition of negativity},
\href{https://doi.org/10.1103/PhysRevA.98.032302}{Phys. Rev. A \textbf{98} (2018) 032302}
[\href{https://arxiv.org/abs/1804.00632}{arXiv:1804.00632}].

\end{thebibliography}
\end{document}